\documentclass[runningheads]{llncs}
\usepackage[T1]{fontenc}
\usepackage{graphicx}
\usepackage{cite}
\usepackage{amssymb,amsfonts}
\usepackage{algorithm}   
\usepackage{algorithmicx} 
\usepackage[dvipsnames]{xcolor} 
\usepackage{algpseudocode}
\usepackage{courier} 

\usepackage{enumitem}
\definecolor{M_green}{HTML}{00A942}

\usepackage{graphicx}
\usepackage{textcomp}
\usepackage{xcolor}
\def\BibTeX{{\rm B\kern-.05em{\sc i\kern-.025em b}\kern-.08em
    T\kern-.1667em\lower.7ex\hbox{E}\kern-.125emX}}

\usepackage{multirow}
\usepackage{lineno,hyperref}
\modulolinenumbers[5]
\usepackage{array}
\newcolumntype{P}[1]{>{\centering\arraybackslash}p{#1}}

\usepackage{tikz}
\usepackage{pgfplots}

\usepackage{geometry}

\usepackage{pgfplots}
\pgfplotsset{width=\linewidth, height=6cm}

\usepackage{multirow}
\usepackage{array}
\newcolumntype{P}[1]{>{\centering\arraybackslash}p{#1}}  

\begin{document}
\title{Resource Utilisation and Optimization for Sustainable Computing}

%
%
\author{Mayank Patel\inst{2,1}\orcidID{0000-0002-7804-4017} \and
Minal Bhise\inst{1}\orcidID{0000-0003-4364-3930} }
\authorrunning{M. Patel et al.}
%
\institute{Distributed Databases Research Group, Dhirubhai Ambani University 
\email{mayank,minal\_bhise@dau.ac.in}\\
\url{https://sites.google.com/view/ddrg-dau/members/ph-d-scholars/mayank-patel}\\
\url{https://sites.google.com/view/ddrg-dau/home}\and {Manipal Institute of Technology, Manipal Academy of Higher Education, Manipal, India}
}

\maketitle              
\begin{abstract}
Scientific, smart city, and modern IoT applications continuously generate enormous amounts of heterogeneous data at high velocity. For most scientific experiments, the dataset schema is not known in advance. Traditional database management systems cannot handle real-time data loading to keep up with data generation speeds unless provided with more resources. Therefore, the data is initially stored in raw formats to reduce the storage time. The in-situ engines process queries directly on the raw data, eliminating the need to load data. 
However, in-situ engines suffer from high query execution time (QET) due to the necessity of parsing raw data each time \textbf{increasing CPU resource utilization \& energy requirements}.
A comprehensive study of the problems faced during raw data query processing like reparsing, heterogeneous data, high QET for online analytical processing (OLAP) queries are presented here.
It discusses raw data processing \textbf{flow \&} architecture, which explains the operations \textbf{that must be performed} on raw data to increase data maturity, reduce QET, \textbf{and redundant resource utilization}. 
The techniques and tools developed by researchers to resolve classified raw data processing challenges are presented in this work. After analyzing each problem category, the open issues related to raw data query processing have been identified and discussed. The efficient utilization of available resources is the core idea of most techniques. Cloud based data processing also requires optimal allocation of resources to reduce application running costs. Therefore, identifying resources needed by a query for Cloud based systems is crucial. A focused literature survey on resource utilization techniques has been done to understand how to \textbf{monitor resource utilization by employing} available tools to optimize required resources \textbf{or} maximize the utilization of existing resources for raw data query processing.

\end{abstract}
%
%
%
\section{Introduction } \label{sec_1}
\begin{figure}[h]
      \centering
\begin{tikzpicture}

\begin{axis}
[
    width=0.8\textwidth,
     enlargelimits=0.05, 
    xlabel={Year},
    xlabel style={at={(0.5,-5ex)}},
    ylabel={Size (TB)},
    xmin=2003, xmax=2021,
    ymin=0, ymax=700,
      x tick label style={rotate=90, /pgf/number format/.cd, set thousands separator={}},
    xtick={2003,	2004,	2005,	2006,	2007,	2008,2009,2010,	2011,	2012,	2013,	2014,	2015,	2016,	2017,	2018,	2019,2020,	2021},
    ytick={100,200,300,400,500,600,700},
    legend pos=north west,
    nodes near coords,
    xmajorgrids=false,
    ymajorgrids=true,
]

\addplot[
    color=blue,
    mark=square*,
    mark options={}
      ] 
    coordinates {
    (2003,2.8)(2004,7)(2004,9)(2005,	12)(2006,14)(2007,16)(2008,17)(2011,38)(2012,69)(2013,	88)(2014,	116)(2015,	166)(2016,	208)(2017,	265)(2018,	289)(2019,	407)(2021,	652)
    };
    \legend{Dataset Size}
    
\end{axis}

\end{tikzpicture}
\caption{SDSS Dataset Growth}
\label{fig:f1}
\end{figure}
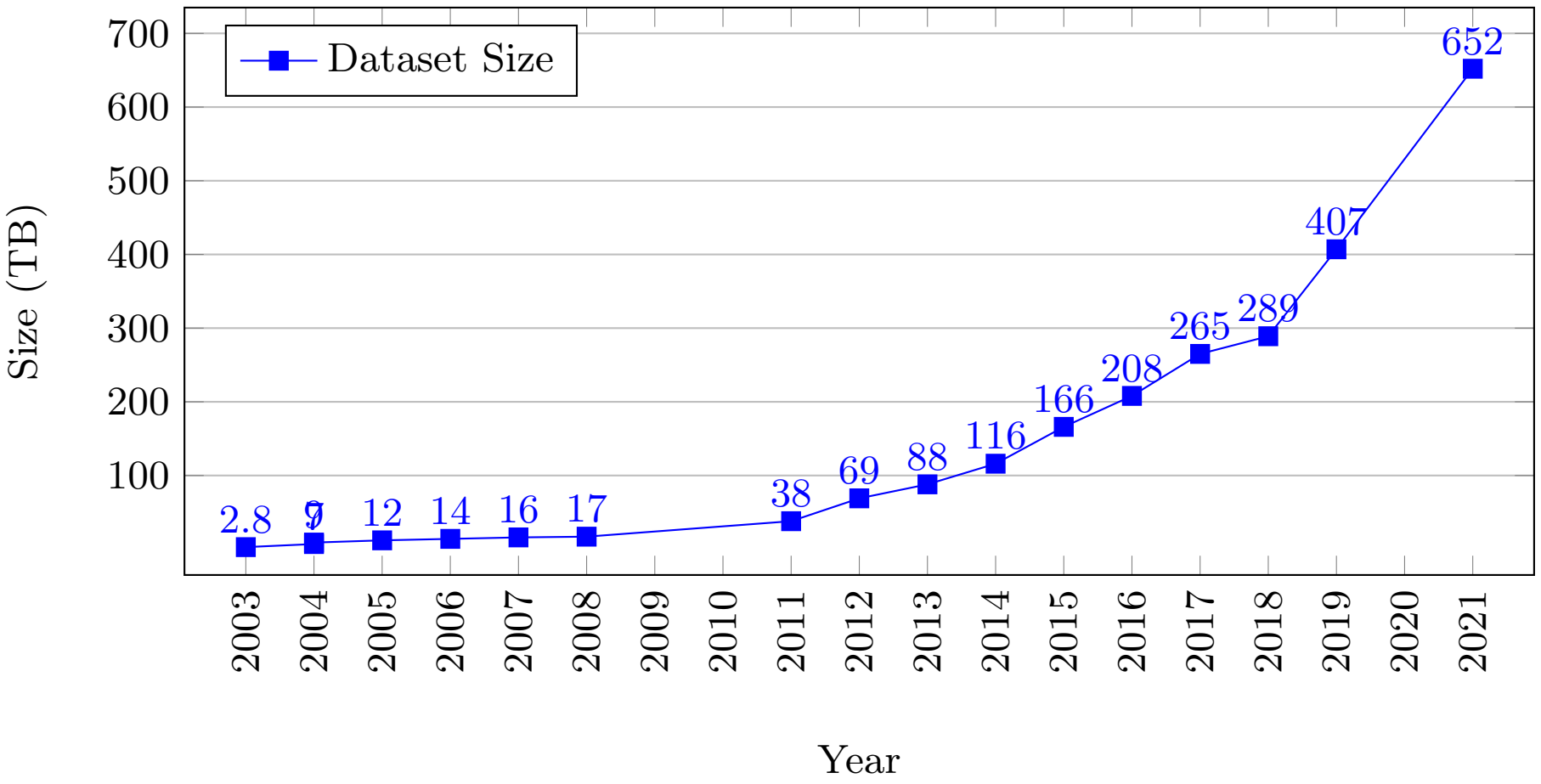

Scientific experiments on Large Hadron Collider LHC generated 2.6PB of data during its initial run started in 2009. The amount of generated data increased by 25times to 90PB during experiments done in 2018 \cite{Storage_CERN}. The future runs at CERN are likely to generate ten times more data due to its improved particle accelerator chain High Luminosity LHC \cite{A_new_schedule_for_the_LHC_and_its_successor_CERN}. For IoT applications, real-time processing of sensors data is challenging due to the high velocity and no downtime. For example, IoT applications like e-bike\cite{Gorenflo_Golab_Keshav_2017} can continuously produce more than 6GB of data every second if applied to just 1\% of vehicles around the globe \cite{1_2_Billion_Vehicles_On_Worlds_Roads_Now_2_Billion_By_2035_Report}. Figure \ref{fig:f1} shows that the volume of Astronomy datasets like Sloan Digital Sky Survey SDSS has also increased by nearly 233 times when comparing version DR-1 released in 2003 to version DR-17 released in Dec 2021 \cite{Abdurro_uf_Accetta_Aerts_Silva_Aguirre_Ahumada_Ajgaonkar_Filiz_Ak_Alam_Allende_Prieto_Almeida_et_al_2022}. Most applications store the generated data in raw format due to its low storage time than loading in a traditional database management system DBMS. The comparison of SDSS \& Earth Observation System EOS revealed that the size of both datasets has increased by nearly 4 times from 2015 to 2021 \cite{Earthdata_Cloud_Evolution_Earthdata}. 

The traditional way of query processing requires the entire dataset loaded and indexed for faster query processing. Performing these operations on the entire dataset requires a considerable amount of time and resources. Most application workload queries require access to small parts of a dataset, which means resources are used in processing unnecessary data. On the contrary, in-situ or raw engines execute queries directly on the raw data, eliminating the data loading time (DLT) and indexing time. However, the query execution time (QET) suffers as required data undergoes parsing, conversion, and tokenization steps during query execution. These in-situ engines do not collect or store the processed data for future queries, which means the resources might be utilized in repetitive processing tasks on the same data for future queries. It can be inferred that neither traditional systems nor in-situ engines utilize resources efficiently. 

Researchers have been doing surveys on traditional and modern systems \cite{Hajjaji_Boulila_Farah_Romdhani_Hussain_2021,Patel_2016}, which included raw data processing as an additional feature. However, survey papers that focus entirely on raw data query processing techniques are limited. A recent survey on raw data exploration tools and systems scrutinized 242 research papers \cite{Alvarez_Ayllon_Palomo_Duarte_Dodero_2018}. It can be considered one of the few large-scale surveys done on approximate query processing and in-situ engines. The goal was to find interactive exploration tools and techniques that could provide responses in less than 2sec for queries executed on distributed raw data files. The tools or systems were chosen if they met CRoss Industry Standard Process for Data Mining. The paper concluded that only one paper satisfied all three interactive processing requirements over distributed raw data files. That paper had proposed querying scientific data using the distributed in-situ analysis technique \cite{Han_Nam_Kim_2017}. Most techniques covered by the survey paper were based on approximation and sampling on raw data files. Therefore, this paper presents a survey on issues encountered while processing the entire raw dataset to achieve 100\% accurate results. The techniques have been categorized based on the issues they propose to resolve. \newline

\textbf{Contributions:} 
Contributions of the paper are as following.
\begin{itemize}
\item 
{The paper establishes a relation between energy requirements and raw data processing tools and techniques. It discusses how different techniques help in reducing energy usage. }
 \item 
 A data architecture explains the lifecycle of raw data. The architecture discusses how raw data gets matured \& what types of tools are being used at different levels.
\item 
The paper identifies key issues that in-situ engines face while processing the raw data. A survey of research papers that addresses those identified issues has been carried out to find open issues.
 \item 
The paper identifies resource utilization as an important open issue and provides a detailed survey on resource optimization, maximization, and cost-based techniques.
\end{itemize}

\section{BACKGROUND INFORMATION }\label{s_2_Background_Information}
This section discusses the background information on raw data and how to query raw data. The raw data section \ref{s_raw_data} defines which data is considered raw data in the context of this survey. The following subsections \ref{s2_2_Raw_Data_Query_Processing} \& \ref{s_Resource_Utilization} discuss how raw data gets processed utilizing hardware resources. The use cases, different approaches to raw data query processing, and general raw data query processing framework are briefed to understand the paper better. The raw data processing architecture explains the relationship between tools, raw data, and maturity levels. 

\subsection{	Raw Data} \label{s_raw_data}
What is raw data? The unprocessed form of data is referred to as raw data. {In the context of this paper, raw data is the data that has not been processed into a specific format nor loaded into a DBMS \cite{Alagiannis_Borovica_Branco_Idreos_Ailamaki_2012b, Silva_Leite_Camata_de_Oliveira_Coutinho_Valduriez_Mattoso_2017}. 
DBMS provides mechanisms to store processed data in well-structured data formats compared to the raw data file formats. DBMS also builds data-specific indexes, partitions, and caching mechanisms on the stored data to facilitate faster data retrieval (query processing). Although data loading is a time- and resource-consuming process, it allows faster analytical and transactional query processing on the stored data.} For example, a temperature sensor observes the surrounding temperature every second and provides it as the output data stream. The data stream is a continuous string of values in an unprocessed format at its source. This data stream can be stored at the sensing source as text, which may be unstructured. These unstructured strings of data are {characterized} as raw data. {Additionally, various temperature sensors may store data in different locations and formats like JSON, CSV, or txt files. Aggregating such heterogeneous data after the arrival of a query is time-consuming.} {Single specific format is needed because a machine can not differentiate DD/MM/YY and MM/DD/YY date formats used by different devices to timestamp the data.}

{The data can be queried faster if pre-processed, indexed, and stored in a data-specific format in a DBMS. In a DBMS, temperature data can be stored as float or double, which allows faster execution of arithmetic operations like finding the average temperature of a place. 
} {Therefore,} researchers also consider semi-structured data formats like CSV, JSON, XML, and others as raw data because the data needs to be parsed, tokenized, and converted to specific data types to combine, relate, and analyze to extract knowledge. The images and audio-video files can be considered a form of raw data storage. {Images can be represented as Flexible Image Transport System FITS, which is stored as human readable raw data files \cite{Zhao_Cheng_Rusu_2015c}.} The Big Data definitions characterize large unstructured raw datasets as big data \cite{Gvishiani_Dobrovolsky_Dzeranov_Dzeboev_2022}. {Big Data applications use raw formats to avoid the high upfront resource requirements of processing raw data with high volume, velocity, and variety.}

{In contrast to raw data, processed or DBMS-loaded data is categorized as matured data in this paper. Section \ref{sec_3_5_1_Maturity_levels} defines data maturity levels, ensuring faster query processing.} 

\subsection{ Use Cases} 

\begin{figure}[ht]
    \centering
    \includegraphics[width=0.7\textwidth]{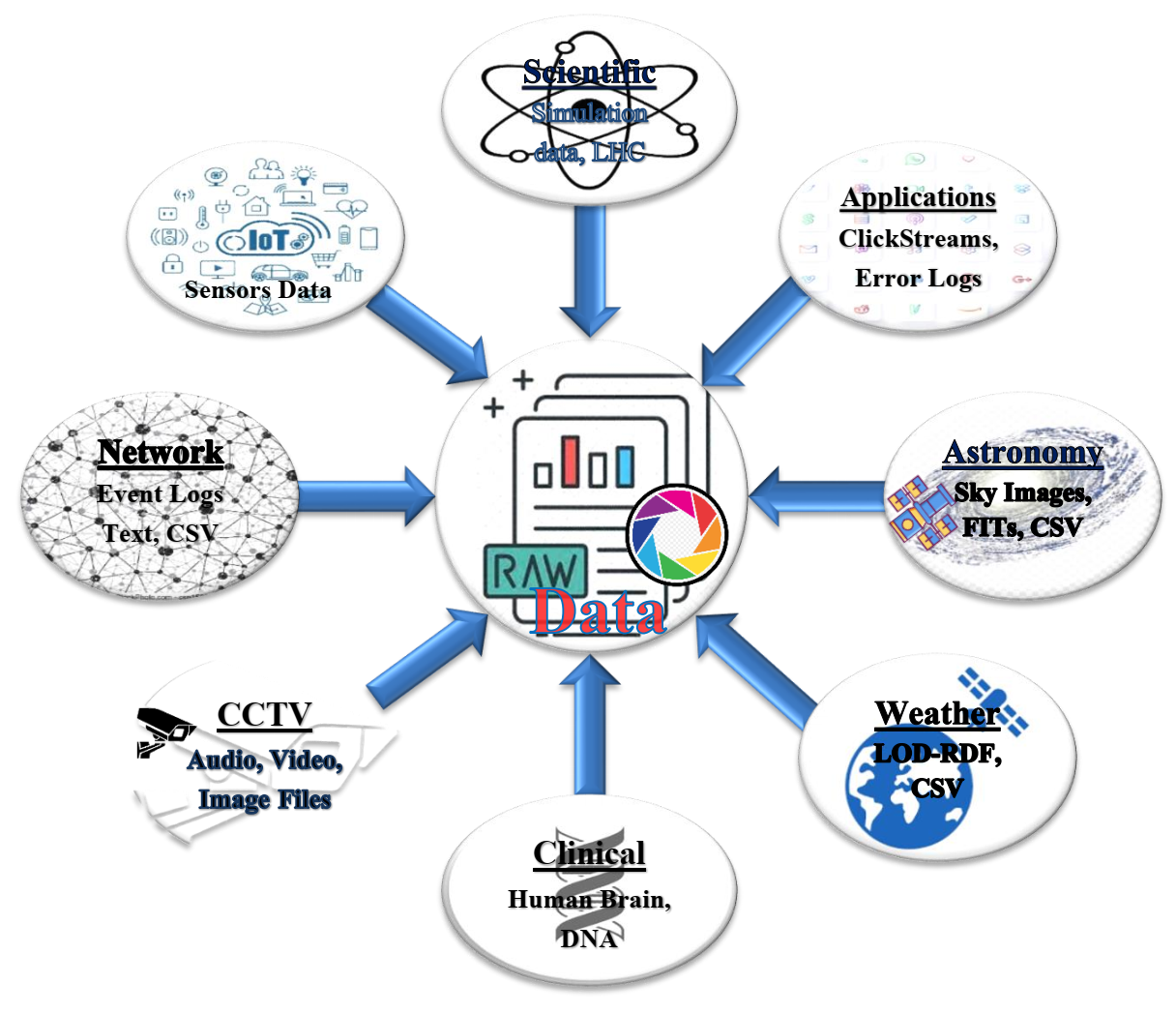}
    \caption{Raw Data Use cases}
    \label{Fig_2_Raw_Data_Use_cases}
\end{figure}

This section lists the real world applications where the generated data is stored in the raw format. The application datasets used for experiments have been cited for reference. Figure \ref{Fig_2_Raw_Data_Use_cases} presents raw data generating applications with their raw data formats. 

\textbf{Scientific:} The scientific applications include raw data from scientific experiments, simulation data, and sensor observations \cite{Silva_Leite_Camata_de_Oliveira_Coutinho_Valduriez_Mattoso_2017}. The generated data needs to be stored in raw format initially due to their unknown schema and velocity. Scientific applications like LHC generate 1TB of sensor data every hour \cite{Abouzied_Abadi_Silberschatz_2013}, \cite{Ailamaki_2011}. The streaming sensor data is filtered in real-time before storing in raw format to accommodate high data velocity. Parts of the LHC experiment dataset are available to users at CERN's open access data portal \cite{CERN_Open_Data_Portal}. The LHC dataset is too large for most traditional systems to be processed in a centralized model. Therefore, CERN provides access to these datasets using Jupyter from Cloud deployed datasets. 

\textbf{Astronomy:} Astronomy is a field of science that studies celestial objects and phenomena. The majority of data observed by telescopes is image data. These images are converted to FITs and CSV formats for better analysis using relational DBMS. Scientists have deployed many telescopes worldwide, including the Hubble and James Webb telescopes launched in space \cite{jakobsen2022near}. Open source astronomical observation datasets like Sloan Digital Sky Survey SDSS have generated images, FITs, and CSV format data reaching 652TB \cite{Abdurro_uf_Accetta_Aerts_Silva_Aguirre_Ahumada_Ajgaonkar_Filiz_Ak_Alam_Allende_Prieto_Almeida_et_al_2022}, \cite{Zhao_Cheng_Rusu_2015c}. The entire astronomy dataset SDSS can be downloaded from the SkyServer website using SQL queries \cite{CasJobs}. 

\textbf{Web applications:} The web applications record user clicks, pages visited, errors, and other event data in raw format to avoid additional load on the servers \cite{Abouzied_Abadi_Silberschatz_2013}, \cite{Alagiannis_Borovica_Branco_Idreos_Ailamaki_2012a}, \cite{Karpathiotakis_Branco_Alagiannis_Ailamaki_2014}. The data is analyzed later to find user access patterns and improve the application features. Most modern applications use WEB APIs to consume data from other sources. The binary file sending is not practical due to different DBMS tools used at source and destination. Therefore, data is transferred in XML, JSON, RDF, or other human-readable formats, which are then converted to required formats at the destination \cite{Balazinska_Deshpande_Franklin_Gibbons_Gray_Hansen_Liebhold_Nath_Szalay_Tao_2007}, \cite{Gorenflo_Golab_Keshav_2017}, \cite{Qin_Sheng_Falkner_Dustdar_Wang_Vasilakos_2016}. TPC provides benchmark datasets like TPC-H, TPC-IoTx for research and benchmarking purposes \cite{TPC_Homepage}.

\textbf{Clinical:} The patient details, DNA sequences, diseases, viruses, and vaccination details are stored at hospitals, clinics, and research facilities. The data may be in physical files, excel sheets on a machine, or in-house servers. These data are protected in many countries by the law. The law restricts the data movement outside the source location, limiting the available resources to process that data. Projects like Human Brain Project kept the different data in their raw format to avoid data transformation to a specific format \& vendor-lock \cite{Karpathiotakis_Manos_Ioannis_Alagiannis_Thomas_Heinis_Miguel_Branco_2015}. The DNA data can be stored as a sequence of DNA bases {A, C, G, T in string format. A work suggests that 1g of single-stranded DNA can hold 455EB of digital data \cite{Castillo_2014}.

\textbf{Weather:} The earth is observed by satellites from space, airborne, and ground sensors which record global images, temperature, humidity, wind speed, and other environmental aspects. According to Committee on Earth Observation Satellites (CEOS), more than 514 Earth observation satellites were launched from 1962 to 2012 \cite{Guo_Wang_Liang_2016}. The 30 satellites of NASA from the Earth Observing System (EOS) project generates more than 3.3 TB of data per day. The volume of EOS project data is estimated to increase by 16 times, from 15PB in 2015 to 246.6PB by 2025 \cite{Earthdata_Cloud_Evolution_Earthdata}. The size of these datasets and streaming nature require stream processing of current data using stream engines and storing them in raw format as historical data for later analysis. The EOS datasets are available on NASA website \cite{NASA_Earth_Science_Data_NASA_Earth_Observing_System2022}. Linked Observation datasets which contained rainfall, humidity, temperature, and other observations, have been used for experimental purposes \cite{Jain_Padiya_Bhise_2017}, \cite{Padiya_Bhise_2017}. 

\textbf{CCTV:} The CCTV images and video format data are also considered one variety of raw data as without processing it, knowledge cannot be extracted. Many smart applications apply machine learning techniques to identify people, animals, or other objects to provide automated notifications and triggered tasks \cite{Moll_Zalewski_Pillai_Madden_Stonebraker_Gadepally_2017}, \cite{Weikum_2011}. Machine learning applications use raw video footage to automate traffic lights and generate challans \cite{Wang_Zhang_Huang_Ghori_Sadiq_Ghani_2018}.

\textbf{Internet of Things IoT:} Most modern applications like Smart Homes, Smart Cities, Smart Devices like smartphones, e-bikes, and self-driving cars are equipped with multiple sensors that generate different varieties of data at configurable speeds \cite{Balazinska_Deshpande_Franklin_Gibbons_Gray_Hansen_Liebhold_Nath_Szalay_Tao_2007}, \cite{D_Silva_Khan_Gaurav_Bari_2018,Gorenflo_Golab_Keshav_2017}. Developers of e-bike application stored the streaming sensor data in raw format \& loaded data later to reduce the data loading time DLT \cite{Gorenflo_Golab_Keshav_2017}. The modern IoT applications also consume data generated by other sensors or sources to automate tasks at houses, factories, and cities \cite{Olma_Karpathiotakis_Alagiannis_Athanassoulis_Ailamaki_2017}, \cite{Puiu_Barnaghi_Member_Tonjes_Kumper_Ali_Mileo_Parreira_Fischer_Kolozali_et_al_2016}. The smart city dataset of CityPulse is available in CSV and Resource Description Format RDF formats \cite{CityPulse_Smart_City_Datasets_Datasets}.

\textbf{Network:} The speed of data transfer has increased worldwide with the introduction of 5G. The package logs, error logs, and other networking events logs are stored in raw formats to avoid additional load on the servers \& other networking devices \cite{Abouzied_Abadi_Silberschatz_2013}. These logs are analyzed to distribute internet traffic, find the fastest routes for packets, and find faults in the network lines or nodes to improve network throughput and reliability.

Google big query provides access to 300 plus datasets, including New York Trips, Weather, and other IoT datasets, with limited 30 days of free access \cite{BigQuery_Cloud_Data_Warehouse_Google_Cloud}. The linked open data of 1301 datasets are also available on the LOD cloud website, which provides datasets in RDF format\cite{The_Linked_Open_Data_Cloud}.

\section{Raw Data Query Processing } \label{s2_2_Raw_Data_Query_Processing} 
{  To analyze the data quickly, it needs to be cleaned, processed, and arranged into a particular format in advance. However, pre-processing of data requires significant time \& resources, which adds to application running costs. 
Different applications have different query processing needs on stored data. Pre-processing the entire dataset may only increase raw data processing costs unnecessarily. For example, many IoT applications need to automate tasks based on their current or last few reading from sensors in real time. They are not required to access all attribute data or past data in real time. Stream engines can handle such tasks, which process only current data collected during a fixed time frame or partition size \cite{Silva_Faria_Barros_Hruschka_Carvalho_Gama_2013}.  However, other applications may need to analyze historical data to make accurate decisions requiring analysis of the entire dataset. 
The subsection \ref{sec_3_1_raw_data_processing_approach} discusses the raw data query processing approaches based on their data processing steps in detail. The advantages and disadvantages of these approaches have also been discussed to understand each of them better. Other approaches like sampling and stream processing are not considered here as they provide approximate answers considering only some part of the dataset.}

\begin{figure}[htbp]
    \centering
    \includegraphics[width=0.7\textwidth]{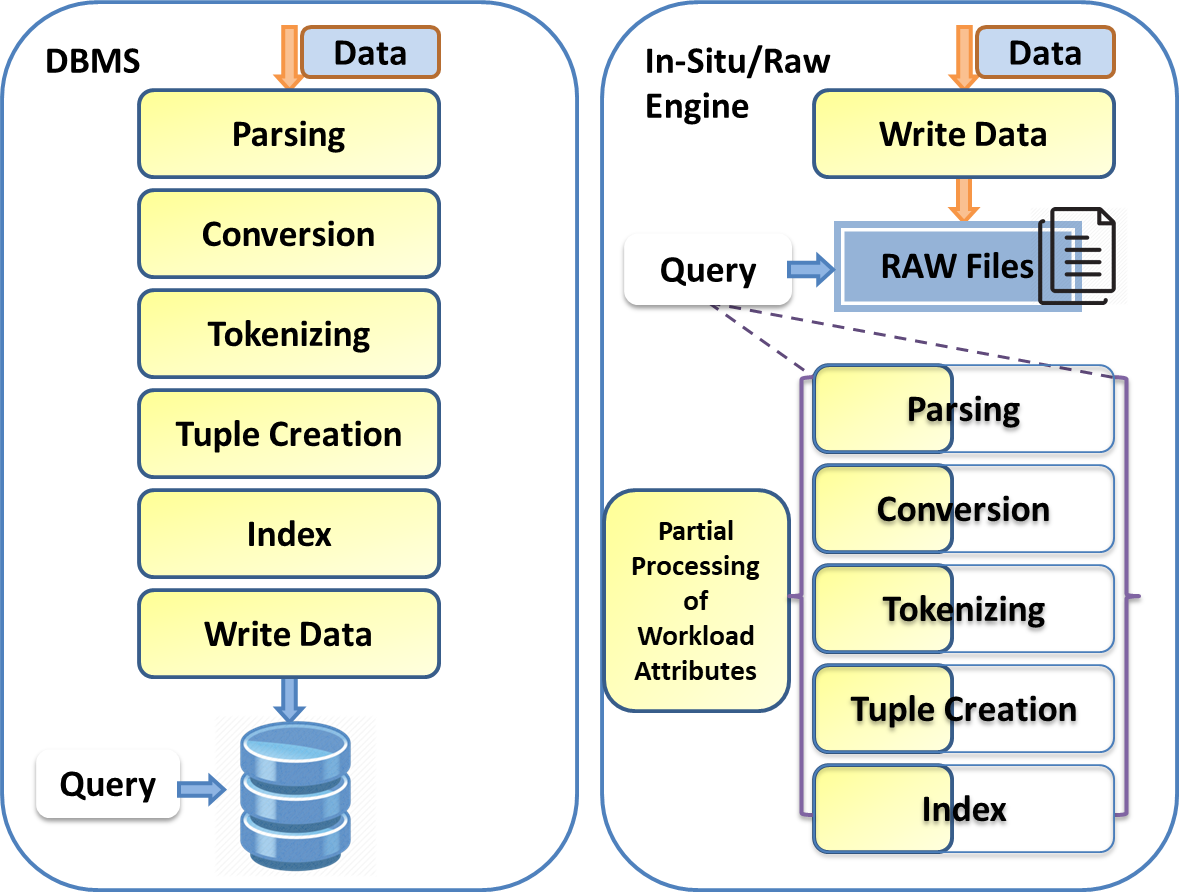}
    \caption{Data to Query flow in DBMS \& In-situ/Raw Engines}
    \label{Fig_3_Data_to_Query_flow_in_DBMS_Raw_Engines}
\end{figure}

\subsection{Raw Data Processing Approaches} \label{sec_3_1_raw_data_processing_approach}
{This section discusses various approaches to processing raw data to answer the queries. 
The raw data query processing approaches have been categorized in mainly three categories based on how and when raw data gets processed:
1) traditional, 2) in-situ, and 3) hybrid approaches. Different applications choose one of these approaches based on the data processing requirements of the application.  }

\subsubsection{Traditional Approach} 
The traditional way requires the entire dataset to be loaded into DBMS as shown in Figure \ref{Fig_3_Data_to_Query_flow_in_DBMS_Raw_Engines}.  The data loading process parses, tokenizes, and converts the raw data into required data types and stores the processed data in a DBMS-specific format. {It requires substantial time and resources before the execution of workload queries can even start. However, future queries access processed data stored in databases, eliminating reparsing. The pre-processed data also helps in providing query results faster.} Analytical query processing (OLAP) on traditional row store DBMSs is slow due to high I/O costs from reading the entire records compared to column stores \cite{Abadi2008}, \cite{Abadi_Boncz_Harizopoulos_2009}. At the same time, online transaction processing (OLTP) queries are faster in row stores. 

Indexes can help in getting data faster. However, index generation as a part of data loading tasks can substantially increase DLT. Indexes become impractical compared to data scanning as the data selectivity increases \cite{Kester_Athanassoulis_Idreos_2017}. Therefore, column store DBMSs have been used to reduce the I/O cost of reading entire columns \cite{Abadi_Madden_Hachem_2008}, \cite{Abadi_Boncz_Harizopoulos_2009}, \cite{Stonebraker_Abadi_Batkin_Chen_Cherniack_Ferreira_Lau_Lin_Madden_ONeil_et_al_2018}. The column stores introduced sorting and compression of columns to further minimize I/O costs. However, the data loading time in column stores is higher due to the storage of individual attribute values at different disk locations with additional sorting \& compression steps. 
E. Petraki E. et al.\cite{Petraki_Idreos_Manegold_2015}, M. Boissier \cite{B_Dj_Schlosser_Faust_2016}, and T. Padiya et al. \cite{Padiya_Bhise_2017} have proposed incremental shorting, partitioning, and refining indexes in later stages as they gather workload information. 
The delayed partitioning and index creation may become ineffective when workload changes are rapid. This demonstrates that it is challenging to organize the data beforehand efficiently, while query processing on the well organized preprocessed data can reduce QET.

\subsubsection{In-situ Approach} 

In-situ engines allow executing queries on the entire dataset without loading it. Figure \ref{Fig_3_Data_to_Query_flow_in_DBMS_Raw_Engines} shows that raw data is immediately available for executing queries using in-situ or raw engines, while the traditional way requires the entire dataset to be loaded into DBMS. The in-situ engines delay the processing of raw data until the arrival of the query. This delay enables us to identify the data required by the query. The data processing steps of tokenizing, parsing, and datatype conversions can be optimized by knowing the exact query requirements for in-situ engines compared to traditional systems. If the query requires only a part of the data, the partial processing method can save a considerable amount of data to result time for larger datasets. However, the delayed processing increases the QET time of initial queries compared to traditional row or column store DBMS \cite{Alagiannis_Borovica_Branco_Idreos_Ailamaki_2012a}. NoDB engine cached processed data to reduce the QET time for future queries \cite{Alagiannis_Borovica_Branco_Idreos_Ailamaki_2012a}, \cite{Alagiannis_Borovica_Branco_Idreos_Ailamaki_2012b}. However, the cached data gets discarded to process new data, introducing the reparsing. Additionally, the online analytical query processing (OLAP) needs to access the whole raw data file to extract single column data, which is slower than compressed columnar access in column stores. Hence, permanently keeping data in an unprocessed raw format is not ideal when parts of the dataset are frequently required. 

\subsubsection{Hybrid Approach} 

Hybrid systems containing in-situ engines and DBMS allow the execution of queries on raw datasets immediately. At the same time, the DBMS component is used to save the data processed by in-situ engines for future queries \cite{Abouzied_Abadi_Silberschatz_2013}. Invisible loading\cite{Abouzied_Abadi_Silberschatz_2013}, SCANRAW\cite{Cheng_Rusu_2015} propose incremental raw data loading into DBMS. These hybrid systems may use multiple tools, needing a framework to handle the query execution and data loading tasks. The in-situ and DBMS used to build a hybrid system may not be compatible. In such cases, DBMS or In-situ engines cannot access data processed by other systems, necessitating data required by a query in either raw or database format. Another workaround would require combining results from multiple tools for each query. 


\begin{figure}[t]
    \centering
    \includegraphics[width=0.7\textwidth]{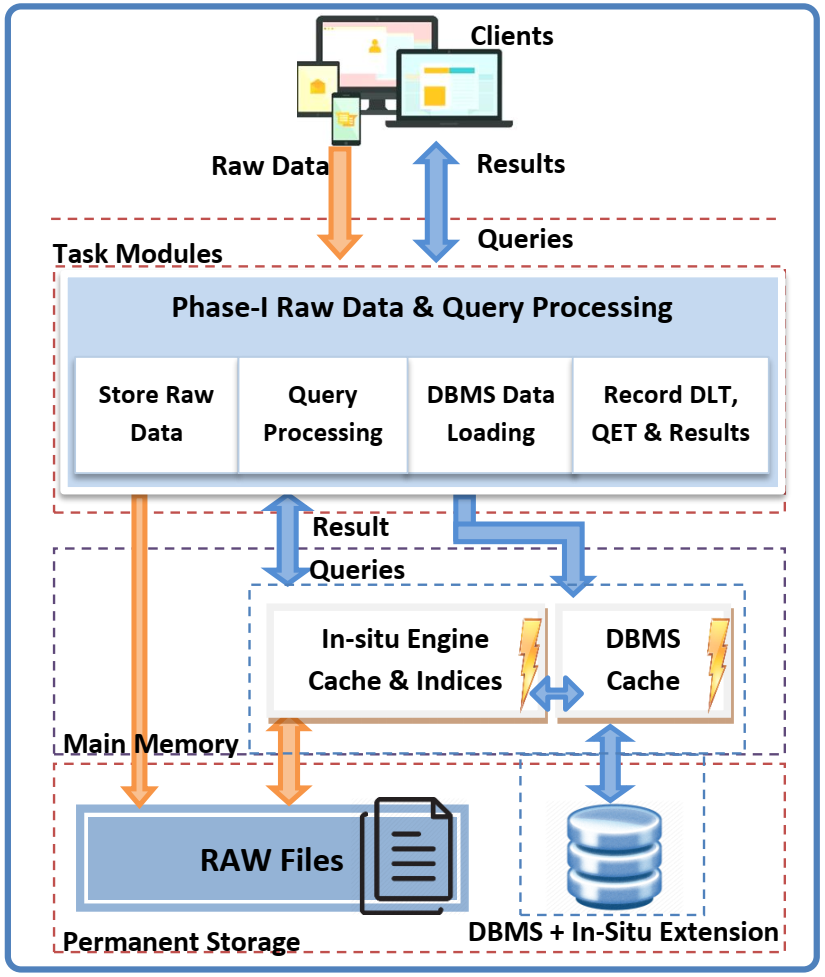}
    \caption{Generalized Implementation Framework  of Hybrid Systems }
    \label{Fig_4_General_Framework}
\end{figure}

Researchers have proposed hybrid frameworks that combine functionalities of both in-situ engines and traditional DBMS. Figure \ref{Fig_4_General_Framework} displays a {general hybrid framework used to answer queries on raw data.} In this framework, applications reduce DLT by storing streaming data in raw format and loading them into DBMS later to improve QET \cite{Abouzied_Abadi_Silberschatz_2013}, \cite{Alagiannis_Borovica_Branco_Idreos_Ailamaki_2012a}, \cite{Cheng_Rusu_2015}, \cite{Zhao_Cheng_Rusu_2015c}, \cite{Patel_Bhise_2019}, \cite{Ding_Tang_Liang_Elmore_Krishnan_2021}, \cite{Mershad_Hamieh_2021}, \cite{Patel_Bhise_2022}. The framework must be capable of handling basic tasks like storing data into raw files, loading raw data into DBMS, and executing queries on raw files and databases. The in-situ engines can be an extension to DBMS or a separate tool that allows query processing on raw files with processed data caching and DBMS data loading features\cite{Alagiannis_Borovica_Branco_Idreos_Ailamaki_2012a,Patel_Yadav_Bhise_2021,Patel_Bhise_2022}. The Hadoop with map-reduce jobs was initially used as an in-situ engine while MonetDB as a traditional column store DBMS to store processed data \cite{Abouzied_Abadi_Silberschatz_2013}. The NoDB proposed modifying the traditional database management system PostgreSQL as PostgresRAW to query the CSV files using SQL \cite{Alagiannis_Borovica_Branco_Idreos_Ailamaki_2012a}. PostgresRAW is one of the few in-situ engines providing DBMS features like querying raw files using SQL. PostgresRAW is open source and available on GitHub \cite{GitHub_HBPMedical_PostgresRAW}. 
M. Patel et al. have used PostgresRAW and PostgreSQL to build a raw data query processing framework to handle streaming raw data for IoT applications \cite{Patel_Bhise_2019}. 
Researchers have also implemented in-situ extensions into prototype systems like DataPath \cite{Borovica_Gajic_Appuswamy_Ailamaki_2016} and SCANRAW \cite{Cheng_Rusu_2015}. Recent research has shown how workload execution time is affected by data distribution among raw files and databases \cite{Patel_Yadav_Bhise_2021,Patel_Bhise_2022}.

\subsection{Resource Utilization}\label{s_Resource_Utilization}

Performing data processing tasks requires three main hardware resources CPU, RAM \& IO. Performing raw data parsing, tokenization, and data type conversation tasks require CPU resources. {Recent studies have noted that over 55\% of energy is utilized by CPU resources in cloud data centers \cite{ordonez2024energy, katal2023energy}.} RAM resource caches the data required by the CPU for faster processing. IO resources are the storage devices that save the raw or processed data permanently for future use. \textbf{This section discusses the resource utilization aspects for the approaches explained in the earlier section \ref{sec_3_1_raw_data_processing_approach}.} 

\subsubsection{Traditional Approach} 
The traditional way of loading raw data into DBMS requires significant CPU resource time before queries can be executed on the raw data. Query processing on the loaded data requires less time and resources. However, most application queries do not access the entire dataset to obtain the required results \cite{Stoica_Radu_Justin_J_Levandoski_2013}, \cite{B_Sheng_Taylor_Qin_2015}, \cite{Jain_Padiya_Bhise_2017}. This means the resources are used in processing the data, which workload queries may never use. It can be derived that resources are used in processing unnecessary data. On the other hand, if data is pre-processed beforehand, the resources used during query execution are significantly less compared to the in-situ approach.

\subsubsection{In-situ Approach} 
{In-situ engines work directly on the raw data. They reduce the upfront requirement of resources to load data as they store the data in raw format. However, the raw data needs to be processed after the arrival of the query. This implies that the resources required by in-situ engines during query processing are significantly higher than in traditional DBMSs where data is pre-processed. In-situ engines may utilize fewer resources overall if the queries require a very small part of the dataset to answer a query because in-situ engines may save time \& resources by only processing the raw data required by arrived queries \cite{Zhao_Cheng_Rusu_2015c, Palkar_Abuzaid_Bailis_Zaharia_2018}. In-situ engines generally cache the processed data in the main memory and discard it as query execution completes. Because of this, in-situ engines require more resources in the long term because they have to process the raw data multiple times \cite{Alagiannis_Borovica_Branco_Idreos_Ailamaki_2012a,Abouzied_Abadi_Silberschatz_2013,Cheng_Rusu_2015,Cheng_Rusu_2014,Kester_Athanassoulis_Idreos_2017}.} This repetitive processing of raw data issue is also known as raw data reparsing. This means in-situ engines are not optimized to utilize minimal resources.

\subsubsection{Hybrid Approach} 
{Hybrid approaches provide multiple possibilities for processing raw data as they work with both traditional \& in-situ. The first case, where multiple tools are used and cannot access data processed by each other, may utilize twice as many resources because raw data gets processed by multiple tools, i.e., one time for in-situ and a second time for DBMS. Secondly, tools \& techniques like Invisible loading\cite{Abouzied_Abadi_Silberschatz_2013} \& SCANRAW\cite{Cheng_Rusu_2015}, the data processed by in-situ engine is accessible by DBMS tools and does not require processing raw data again. However, loading data incrementally utilizes more resources eventually than upfront loading when queries access the entire dataset. Regardless, this approach is beneficial for cases where data is not continuously generated, as there is enough time to process the data later. This reduces the requirement of a substantial amount of hardware resources upfront. RAW-HF loads frequently accessed data into DBMS while keeping the rest in raw files. It allows execution of join queries on data residing in DBMS and raw files \cite{Patel2024_RAW_HF_ICEIS, Patel2024_RAW_HF_SOFTWAREIMPACTS}. This allows RAW-HF to conserve resource utilization from data loading steps, with a less frequent burden of accessing data from raw files using NoDB \cite{Alagiannis_Borovica_Branco_Idreos_Ailamaki_2012a} extension. Nevertheless, such tools are still in the research or development phase. Therefore, most production architectures use multiple matured tools, which cannot access the data processed by each other. The following section \ref{sec_3_3_Raw_Data_Processing_Architecture} discusses these architecture and data processing flow in detail.}

\subsection{\textbf{Raw Data Processing Architecture } }\label{sec_3_3_Raw_Data_Processing_Architecture} 

{This section discusses architecture and data flow on how raw data gets processed by different database management systems and in-situ engines. As presented in Figure \ref{Fig_3_Data_to_Query_flow_in_DBMS_Raw_Engines},} raw data processing steps may differ based on the tool used. The in-situ engines do not store the processed data, while database management systems create a copy of the dataset in their specific database formats to answer the queries. Different partitioning techniques allow different partitions to be stored in multiple formats and storage levels. Data residing in a specific format and storage medium may answer queries faster than un-processed data or data stored in a slower storage medium. The raw data maturity levels have been defined in this paper to identify which combinations are faster. 

Figure \ref{Fig_6_Raw_Data_Processing_Architecture} shows the raw data processing architecture to demonstrate how raw data gets processed to reduce QET. The diagram shows the lifecycle of raw data beginning from raw data generating sources to caching of frequently accessed data in main memory. The generated data is initially stored in raw format, which can be queried using query processing tools listed on the left. The traditional database management tools require raw data to be loaded into a database format. The architecture displays the type of data processed by the tools in the middle with data characteristics. The data characteristics show the format of the data. For example, text format is unstructured, CSV \& JSON are semi-structured, and database format is fully structured. The tools that process those different data formats have been displayed on the same level, i.e., stream processing or in-situ engines work on raw data, while DBMSs work on databases. The last column on the right shows the defined maturity level of raw data for that combination. 

\begin{figure*}[htbp]
    \centering
    \includegraphics[width=0.95\textwidth]{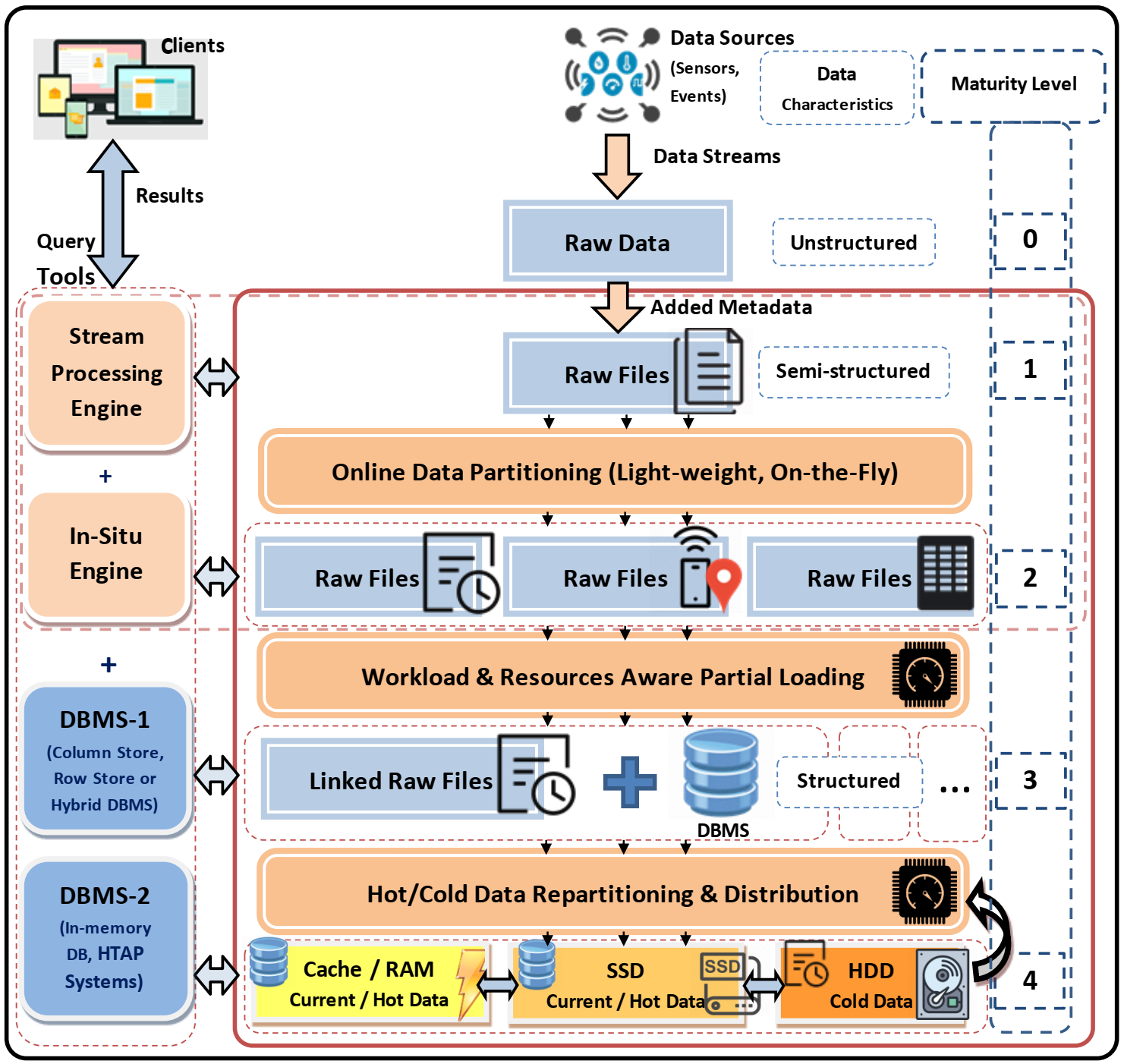}
    \caption{Raw Data Processing Architecture}
    \label{Fig_6_Raw_Data_Processing_Architecture}
\end{figure*}

\subsubsection{Maturity Levels } \label{sec_3_5_1_Maturity_levels} 

This section discusses the Maturity levels of raw data. These levels have been defined based on operations executed on the data, format of data, and the tools used at that level. The raw data passed through multiple operations have a higher maturity level. These operations include data parsing, data type conversion, partitioning, caching, and others. These operations allow data processing tools to execute queries faster using required partitions. At level 0, data has not gone through any processing steps. 
The level 1 data is processed to relate it with metadata, making the raw data queryable. Data residing at level 2 is partitioned, allowing queries to process only required parts of raw data. Levels 3 \& 4 allow access to preprocessed data, reducing QET compared to raw data accesses. A detailed explanation of different operations performed at each level has been discussed.

\textbf{Level 0:} At the 0th level of data maturity, the data has no meaning, or no knowledge can be gained. One cannot identify what the data stands for by seeing only the observed values. It is impossible to identify a value as temperature, age, or another number. The values need additional information like observation unit in Celsius or Fahrenheit, observation location, date \& time of observation. This additional information that gives the values their meaning is often called metadata. 

\textbf{Level 1:} The metadata is added based on sensor details and application domain knowledge to provide meaning to data. The data with metadata is then stored as a comma or other delimiter separated text format in files. These text files have been called raw data files or raw files in short in research papers. It is the most common form of data storage as it's easy to store and human-readable. Most applications discussed in the use cases section used raw format to store the streaming data. The stream processing engines or in-situ engines work at this level, which process this semi-structured data to obtain query results. 

\textbf{Level 2:} Partitioning raw data streams or original raw dataset files using lightweight partitioning techniques reduces data processing time for future queries. These basic partitioning techniques use domain knowledge, schema, time, location, or sensor id to partition the dataset into smaller files \cite{Lu_Cheng_Gong_Guan_2011}. Smaller files reduce the IO cost for in-situ or raw engines as most queries require only part of the entire dataset. For example, suppose a weather dataset is partitioned based on location. In that case, queries like “finding the average temperature of a particular location” only need to process that specific location covering files.

\textbf{Level 3:} At level 3, the spatial-temporal, workload \& resource aware partitioning techniques identify the hot data for loading into DBMS \cite{Abouzied_Abadi_Silberschatz_2013,Cheng_Rusu_2015}. While cold or unused data can be kept in raw format \cite{Zhao_Cheng_Rusu_2015c,Patel_Yadav_Bhise_2021,Patel_Bhise_2022}. The online analytical processing OLAP is faster on loaded data than the previous levels accessing semi-structured raw data. The data stored in a DBMS has a proprietary data storage structure. Other DBMSs or external tools cannot access database files directly. It provides data security, but a single database structure is generally optimized for a few specific types of queries. For example, data stored in Row store databases allow faster transactional processing OLTP while Column stores allow faster analysis of single column data. Therefore, at level 3 \& 4 Hybrid Transactional and Analytical Processing (HTAP) systems execute transactional queries on row stores and analytical queries on column stores. However, such systems suffer from high loading time caused by storing copies of data in multiple DBMSs \cite{Sirin_Dwarkadas_Ailamaki_2021}.

 \textbf{Level 4:} The 4th level of maturity is gained when frequently used data is further partitioned into hot \& cold. The partitioning techniques use workload information, data access logs, available resources, or other application requirements to distribute the hot data among faster storage mediums like RAM or SSD while cold data to HDD \cite{Borovica_Gajic_Appuswamy_Ailamaki_2016,Jain_Padiya_Bhise_2017,Kipf_Pandey_Bottcher_Braun_Neumann_Kemper_2019}. The most frequent or current data is cached in RAM to reduce QET. The hot data changes when workload changes or shifts from old to newer data, requiring re-partitioning and rearrangement. There are no additional levels of data maturity except caching results, refreshing query results, and using summaries to answer the frequent queries \cite{Kipf_Pandey_Bottcher_Braun_Neumann_Kemper_2019,Shang_Liang_Tang_Ding_Elmore_Krishnan_Franklin_2020}. Data with high maturity levels reduces QET time and resource utilization during query execution.

 Summary of all the maturity levels is shown in Table \ref{Table_1_Raw_Data _Maturity}. It shows the details of data \& file format, partitioning technique, storage location of partitions, data to query time,  faster analytics, and query processing tools used at every level.

 \begin{table*}[htbp]
\caption{Raw Data Maturity}
\label{Table_1_Raw_Data _Maturity}
\begin{tabular} {|P{0.05\linewidth }| P{0.19\linewidth }|P{0.13\linewidth }|P{0.08\linewidth }|P{0.08\linewidth }|P{0.08\linewidth }|P{0.18\linewidth }|}
\hline
\textbf{Mat-urity Lvl.} & \textbf{Data \& File Format}               & \textbf{Partition Type}            & \textbf{Storage Location} & \textbf{Data To Query Time} & \textbf{Faster Analytics} & \textbf{Data Processing Tools}                 \\ \hline
0                      & Raw – Unstructured (Text, CSV)             & None                               & Device Level              & Low                         & No                        & NA                                             \\ \hline
1                      & Raw – Semi-structured (CSV, JSON, XML)     & None                               & HDD                       & Low                         & No                        & Stream Processing \& In-situ Engines  \cite{Alagiannis_Borovica_Branco_Idreos_Ailamaki_2012a} \\ \hline
2                      & Raw – Semi-structured (CSV, JSON, XML)     & Time, Location, Schematic \cite{Lu_Cheng_Gong_Guan_2011} & HDD                       & Low                         & No                        & In-situ Engines                                \\ \hline
3                      & Raw \& Database (CSV, JSON, XML, Binary)   & Workload Aware \cite{Zhao_Cheng_Rusu_2015c}            & HDD                       & Moderate                    & Yes                       & DBMS(s) (HTAP) + In-situ Engines                         \\ \hline
4                      & Database \newline  (Binary) & Hot/ Cold \cite{Jain_Padiya_Bhise_2017,Stoica_Radu_Justin_J_Levandoski_2013}       & HDD, Main Memory          & High                        & Yes                       & DBMSs (HTAP \cite{Sirin_Dwarkadas_Ailamaki_2021})                 \\ \hline
\end{tabular}
\end{table*}

\section{Research Issues } \label{s_4_research_issues}
Different applications have various data processing requirements for varying data generation speeds, various formats, and vast dataset volumes. Every application requirement has assorted solutions to process data efficiently. This work presents a survey on issues faced while executing queries on raw data and classifies research papers that propose to solve the identified issues. Every category section includes a brief explanation of the raw data processing issue in question and a literature survey on essential techniques proposed by researchers.
 
\subsection{ In-situ Processing }
This section discusses the evolution of raw data query processing from writing file-specific codes to using standard query language SQL to answer queries over raw files. In-situ engines need to execute queries directly over raw data files. The traditional way of querying raw files was to write a code to open that file and read the file line by line. The main challenge faced while querying raw data is the reparsing. Most engines cache the processed raw data in the main memory to answer the current query. The cached data gets discarded once the execution of the query is complete. Therefore, the data gets fetched from the raw file whenever a query wants to access the same data. In contrast, traditional DBMS loads the entire data into the database, which incur high data loading cost to eliminate the reparsing. The following No Loading and Main Memory Caching subsections discuss techniques and tools researchers developed to answer queries without loading raw data into DBMS. The tools and techniques covered in the No Loading section discard the processed data as soon as query execution is complete, keeping the data as unprocessed raw format. While second approach caches processed data in the main memory to improve QET of future queries.

\subsubsection{No loading}
This section discusses raw data query processing tools and techniques which do not load data into DBMS. Loading data into DBMS creates copies of original raw data files as databases which require more storage space. It is possible to delete the raw data files loaded into a DBMS. However, organizations keep the raw data because data loaded into databases is converted into a DBMS specific binary file structure. Other tools or DBMSs cannot process these binary files. It is also known as the vendor lock-in problem. Therefore, raw files are retained to keep the data available for processing by other tools and applications.  

Initially, the motivation for querying raw data files was to gain basic information and not perform analytical queries. Developers wrote only the necessary \textit{C} or \textit{Java} codes to open the raw files and filter the required information. However, this coding method becomes inefficient for performing complex analytical operations on raw data due to long query specific codes. Therefore, Just-in-time operators generate specialized codes to  process raw data efficiently based on query requirements \cite{Karpathiotakis_Manos_Ioannis_Alagiannis_Thomas_Heinis_Miguel_Branco_2015}. Systems like Hadoop and Bigtable have been developed, which use Map-Reduce jobs to query large raw data files using multiple CPU cores or distributed environments. These Map-Reduce jobs are highly parallel and can divide the tasks into small subtasks to multiple CPU cores or data processing nodes for processing. These systems also merge results of subtasks to generate final results. In Map-Reduce jobs, Mapper code assigns key-value relations to data, and Reducer code performs the required operations on the data. 

The issue with Map-Reduce codes is that they are less reusable, which increases the efforts required to query the raw data. To overcome the issue, R. Chaiken et al. at Microsoft have developed a declarative and extensible scripting language called Structured Computations Optimized for Parallel Execution (SCOPE) to query raw data directly \cite{Chaiken_Jenkins_Larson_Ramsey_Shakib_Weaver_Zhou_2008}. SCOPE has a SQL-like structure that is standard and easy to use. Users only need to replace the relational table names with the actual raw file names to query the raw data. MySQL and Oracle also supported querying raw files using their CSV engine and external table features \cite{Reus_2013,Witkowski_Colgan_Brumm_Cruanes_Baer_2011}.  A two-pass, Mison, and speculative parsing approaches extract records faster from raw files \cite{Li_Katsipoulakis_Chandramouli_Goldstein_Kossmann_2017,Ge_Li_Eilebrecht_Chandramouli_Kossmann_2019}. Mison is used to parse JSON files, while two-pass ad speculative parsing techniques have been applied to CSV files.


\subsubsection{Main Memory Caching}\label{s_1_2_Main_Memory_Caching}
Researchers have proposed different main memory caching and indexing strategies for raw data to overcome the reparsing issue without loading data into DBMS. Initially, tools that can process raw data files directly and cache the processed data into the main memory were developed. In-situ engines like NoDB cached and indexed the raw data for faster query processing \cite{Alagiannis_Borovica_Branco_Idreos_Ailamaki_2012a}. The NoDB is one of the first few raw data query processing tools with DBMS-like features. Like SCOPE \cite{Chaiken_Jenkins_Larson_Ramsey_Shakib_Weaver_Zhou_2008}, MySQL CSV engines, Oracle External Tables, and NoDB also allow executing SQL queries on CSV files. Another work named Slalom extended the caching and index creation by generating partition specific indexes for logically partitioned raw data \cite{Olma_Karpathiotakis_Alagiannis_Athanassoulis_Ailamaki_2017}. Slalom created best suited indexed for the partition on the fly based on query access patterns. Data vaults cached raw data into arrays to improve analytical queries \cite{Ivanova_Kersten_Manegold_2012}.

Novel caching strategies have been developed to handle different raw formats. ReCache proposes to cache processed JSON or CSV raw data, which improves overall query processing time by 19-75\% \cite{Azim_Karpathiotakis_Ailamaki_2017}. As the new data arrives or workload changes, the cached data needs to be replaced. An adaptive cache mode selection algorithm (Acme) considers the dataset, main memory size, and workload to choose the optimal cache mode at run time to accommodate workload changes \cite{Azim_Nadeem_Ailamaki_Polytechnique_2018}. Data Vaults cached column data into array structures to reduce analytical query processing time \cite{Ivanova_Kersten_Manegold_2012}. However, caching entire columns consumes a large amount of main memory space. 
Therefore, S. Palkar et al. have proposed to cache only one column completely and filter the remaining column rows based on the query condition to reduce memory consumption \cite{Palkar_Abuzaid_Bailis_Zaharia_2018}.  Another issue that leads to the removal of cached data is the updation of raw files. Alpine is a prototype that logically partitions the raw files and keeps track of the updates executed on the raw file \cite{Anagnostou_Olma_Ailamaki_2017}. If any file is updated, Alpine triggers Watchdog and adds a log entry to process before or during query execution to provide updated results. Alpine only updates the binary cache, indexes, and positional maps for the updated logical partition, reducing recaching and reparsing overhead.

Main memory space is a limited resource. Large datasets cannot be cached entirely in the main memory. Caching only frequently access data uses less memory than caching an entire dataset. It enables faster processing of larger datasets with available resources. However, changing workload and the addition of new data require processed data to be removed from the memory. Therefore, main memory caching techniques can not completely eliminate reparsing.

\subsection{ Raw Data Loading}

This  section survey techniques that retain processed data for future queries to eliminate reparsing. Traditional DBMS have low query execution times because the queries get executed on preprocessed data stored in DBMS. T. Muhlbauer et al \cite{Muhlbauer_Rodiger_Seilbeck_Reiser_Kemper_Neumann_2014} and A. Dziedzic et al. \cite{Dziedzic_Karpathiotakis_Alagiannis_Appuswamy_Ailamaki_2017} have tried to reduce data loading time by developing faster bulk data loading methods for magnetic disks, solid state drives, non-volatile main memory (NVMe), and random access memory file systems (RAMFS). 
S. Kim et al. have also proposed to remove costly steps like sorting and redistribution while streamlining the conversion process to improve data loading in array-based DBMS SciDB \cite{Kim_Lee_Kim_Moon_2018}. However, best bulk loading techniques like COPY require 9x more resources to load the entire dataset into a database compared to raw storage \cite{Patel_Bhise_2019}.  Figure \ref{Fig_5_DLT_Time_Comparision} shows the results of data loading experiments done on traditional data management systems and in-situ engines. It is visible that storing data in raw data files takes only 11.4\% of the time compared to traditional database loading time.

\begin{figure}[h]
      \centering
\begin{tikzpicture}
\begin{axis}  
[  
width=0.8\textwidth,
    ybar,  
      xlabel style={at={(0.5,-10ex)}},
       x tick label style={rotate=90, /pgf/number format/.cd, set thousands separator={}},
    ylabel={\ Data Loading Time (DLT) (sec)}, 
    xlabel={\ Data Loading Technique},  
    symbolic x coords={Bulk,Transaction,PrepSQL,COPY,Raw}, 
    xtick=data,  
    ymin=0, ymax=4500,
     nodes near coords, 
    nodes near coords align={vertical},  
    ymajorgrids=true,
    ]  
\addplot coordinates { (Bulk,3836.6)(Transaction,1189.5)(PrepSQL,503.2)(COPY,	113.0)(Raw,12.9)};  
  \legend{DLT}
\end{axis}  
\end{tikzpicture}
\caption{DLT time Comparison \cite{Patel_Bhise_2019} }
\label{Fig_5_DLT_Time_Comparision}
\end{figure}
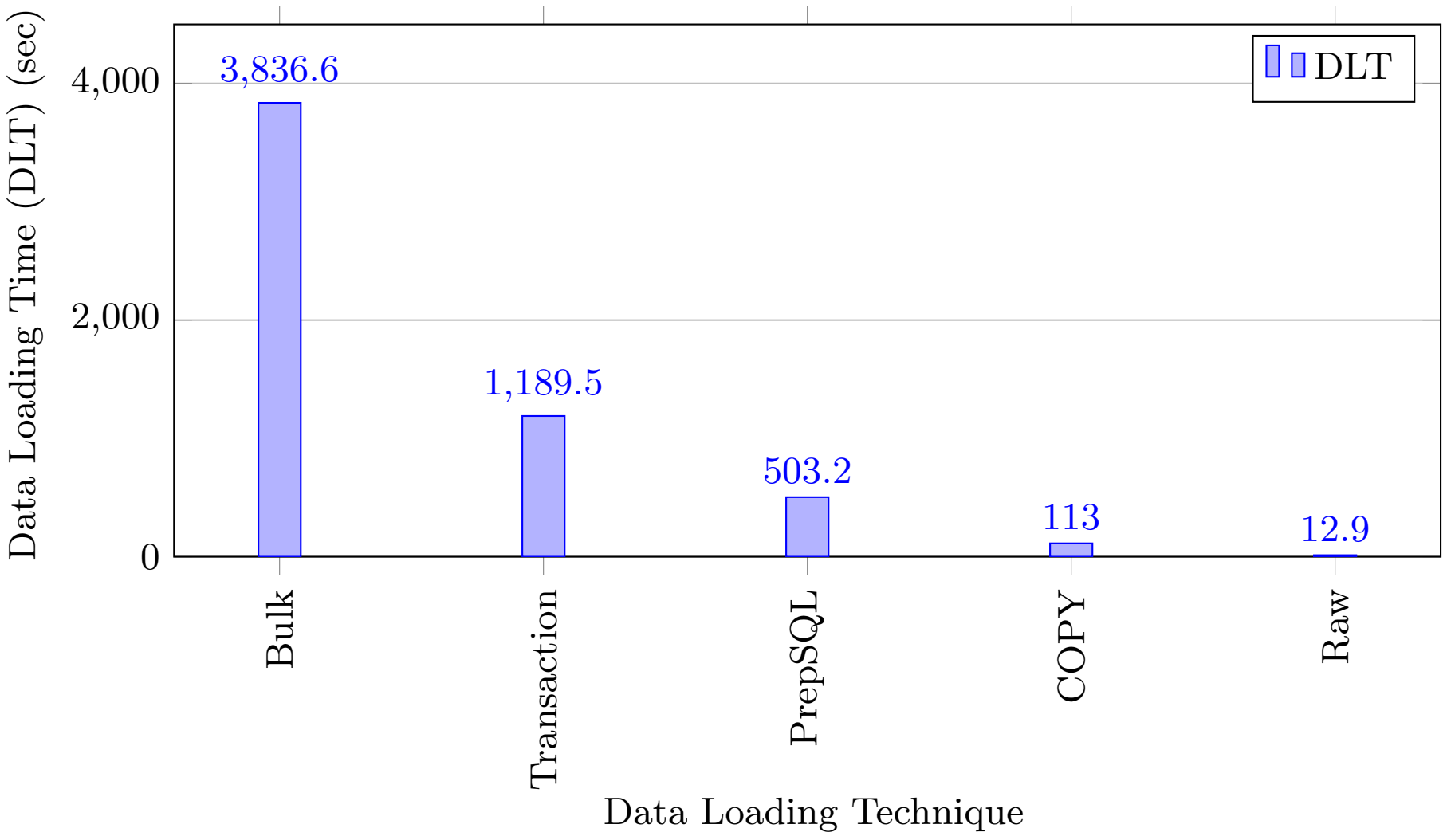
	
Therefore, researchers developed hybrid systems consisting of in-situ engine and row or column store DBMS to reduce upfront utilization of resources required by data loading tasks. The core idea behind hybrid systems is that the in-situ engine executes queries on raw data, while the data processed by in-situ engines is stored in DBMS for future queries. Data loading techniques discussed in this section have been categorized into incremental and partial data loading techniques. Incremental loading techniques gradually load horizontal or vertical data partitions of the dataset into DBMS. In contrast,  partial loading techniques avoid loading entire datasets into DBMS to reduce overall data loading cost or meet resource usage limitations.

\subsubsection{ Incremental Loading }\label{s_3_2_1_Incremental_Loading}

Incremental loading techniques divide the dataset into smaller horizontal chunks or vertical column partitions for gradual loading of the dataset based on workload requirements or resource availability. In 2013, Abadi's group developed an invisible loading technique to store the data processed by Map-Reduce jobs into column store MonetDB \cite{Abouzied_Abadi_Silberschatz_2013}. The technique keeps the processed data in cache until the main memory is full. Once the main memory is completely utilized, the processed data is loaded into DBMS for future queries. Data Vaults tool caches the processed data as arrays in main memory to improve analytical query execution on scientific data \cite{Ivanova_Kersten_Manegold_2012}. Data Vaults incrementally loads these processed column arrays into MonetDB to reduce upfront utilization of resources and time required to load data into DBMS. The IO resource utilization gets reduced once required data is cached in the main memory. 
To utilize idle IO \& CPU resource time, Y. Cheng et al. have developed incremental loading of raw data in parallel to raw data query processing to utilize available resources efficiently \cite{Cheng_Rusu_2015},  \cite{Date_Information_2016}. The SCANRAW technique uses current and historical resource utilization data to adapt to workload changes and switch between data loading and query processing tasks. It also uses min-max summaries of chunks to eliminate scanning of that chunk during query execution. 
All the incremental loading techniques are bound to load the entire dataset into a DBMS if the workload queries accessed all attributes at least once. 
Therefore, researchers have proposed limiting the amount of data loaded into DBMS to maintain faster query execution time. 

\subsubsection{Partial Loading } \label{s_3_2_2_Partial_Loading}

This section discusses the techniques that propose loading only a specific part of the dataset into DBMS while keeping the rest as raw. It has been observed that most application workloads frequently access only a small part of the dataset \cite{Stoica_Radu_Justin_J_Levandoski_2013}, \cite{Borovica_Gajic_Appuswamy_Ailamaki_2016}, \cite{Jain_Padiya_Bhise_2017}. A. Jain et al. have observed that 63\% of query workload can be answered using only 8\% of data \cite{Jain_Padiya_Bhise_2017}. Moreover, the smaller partition size reduced query execution time by 83\%. Workload analysis is required to find frequently accessed data, and changing workload requires repetitive analysis of new workload queries. One paper proposed to vertically partition the dataset into two parts. The first partition represents the frequently accessed dataset which should be loaded into DBMS, while the second partition is kept in raw format due to storage budget limitations \cite{Zhao_Cheng_Rusu_2015c}. 
The cost function developed by W. Zhao et al. compares the total time spent loading and querying required columns using traditional DBMS with the time spent querying raw data to find which attributes should be loaded. It finds attributes that can cover the maximum number of workload queries for a limited storage budget. 

 Another research group proposed a workload and storage aware cost-based partial loading technique WSAC\cite{Patel_Yadav_Bhise_2021} to improve limited storage utilization by 5\% compared to Zhao\cite{Zhao_Cheng_Rusu_2015c} by analyzing actual storage space required by attributes. Techniques using cost functions require a significant amount of time and resources to collect application workload details like dataset size, time required to load each attribute, attribute or partition size on disk, query execution time, and other metadata to accurately decide which attributes to load \cite{Zhao_Cheng_Rusu_2015c}, \cite{Patel_Yadav_Bhise_2021}. A recent paper identified which attributes to load in DBMS based on a lightweight query complexity identification technique QCA by simply analyzing workload query statements \cite{Patel_Bhise_2022}.  QCA identifies attributes required by simple and complex queries to partition the dataset into three part. Attributes used by complex queries are loaded into DBMS, while unused attributes and simple query attributes are kept in raw format to avoid loading entire dataset. QCA also improves parallel workload execution and reduces WET by 25-42\% compared to Zhao \cite{Zhao_Cheng_Rusu_2015c} \& WSAC \cite{Patel_Yadav_Bhise_2021}.	
 
Most cost-based algorithms require correct metadata of dataset and workload queries to make informed decisions. The process of collecting accurate metadata using the original data increases algorithm execution time AET. Researchers have started building machine learning models to approximate necessary metadata values. However, finding accurate metadata without performing these operations on the entire application dataset and query set remains challenging.

\subsection{Approximate Query Processing }
{Real-time stream processing applications often require quick answers when executing queries on large datasets. Such applications may accept approximate or near-correct answers rather than accurate ones. In such cases, Approximate query processing (AQP) techniques are used. The AQPs utilize sampling algorithms, sketches, histograms, wavelets, synopses, sliding window, and online aggregation techniques for progressive, fast, and approximate query results. Sampling algorithms, such as reservoir sampling, reduce data volume by selecting representative subsets, allowing for quick analysis without processing the entire dataset \cite{Vitter1985_Random_sampling}. Sliding window techniques manage continuously arriving data by maintaining a fixed-size view of the most recent data, making it possible to analyze recent trends while ignoring outdated information \cite{Datar2002_SLIDING_WINDOWS}. Stream processing engines, like Apache Kafka and Apache Flink, integrate these methods to handle high-velocity data streams, applying real-time computations, filtering, and aggregations \cite{carbone2015apache, Chaudhuri2017_AQP_No_Silver_Bullet, Li2018_AQP_What_New}. Together, these methods enhance the ability to derive insights from dynamic, large-scale data environments. These techniques access the most recent data or random chunks from the dataset to answer queries approximately. However, most applications may not work with approximate results. Therefore, the remaining sections are focused on techniques that produce accurate results using entire raw files or processing all relevant partitions.   }

\subsection{Interactive Data Exploration }

 {Interactive data exploration techniques utilize users' GUI inputs or queries to explore relevant parts of a dataset incrementally. For example, if any dataset has 50  columns, the tools provide summary or graph results based on query accessing only 5 columns and parsing relevant records instead of the entire raw dataset. These visual or interactive techniques do not process or index the entire dataset in one go, saving upfront resource utilization compared to traditional loading and full scan methods. 
 The relevant part of the raw file gets explored or indexed in detail based on the user's inputs. }  

RawVis is an interactive visual exploration tool developed to query raw data {residing on raw data files}\cite{Bikakis_Maroulis_Papastefanatos_Vassiliadis_2018}. RawVis incrementally builds lightweight indexes in the main memory to keep track of accessed partitions and improve group by operations \cite{Maroulis_Bikakis_Papastefanatos_Vassiliadis_Vassiliou_2021}. RawVis adapts to workload changes by refining indexes based on GUI interactions of users to keep indexes relevant to future queries. The latest update on the RawVis added the functionality of building indexes based on resource availability \cite{Maroulis_Bikakis_Papastefanatos_Vassiliadis_Vassiliou_Maroulis_Bikakis_Papastefanatos_Vasssiliadis_2022}. The resource aware index initialization mechanism uses two approximation algorithms to solve the NP-hard problem of utilizing optimal resources. RawVis is an open-source tool, and it's available on Github \cite{GitHub_RawVis_In-situ_Visual_Analytics_System}. ExDRa tool to query federated raw data by solving the statistical heterogeneity of raw data stored in different formats \cite{Baunsgaard_Boehm_Chaudhary_Derakhshan_GeiBelsoder_Grulich_Hildebrand_Innerebner_Markl_Neubauer_et_al_2021}. 
A detailed survey on interactive data exploration over distributed raw files discusses visualization tools and techniques proposed by A. Alvarez-Ayllon \cite{Alvarez_Ayllon_Palomo_Duarte_Dodero_2018}. {Most interactive exploration techniques keep the data in raw format. Although they cache or index processed data in the main memory, it is for a finite time due to the limited size of the main memory. These techniques are bound to utilize more resources than traditional DBMSs in the long run, which permanently store processed data and indices.} 


\subsection{	Heterogeneous Raw Data} \label{SS_Heterogeneous}
Modern applications need to collect data from multiple external and internal sources to provide specialized features to the users. Different sources may store raw data in various formats like JSON, CSV, XML, text, or HDF5. For example, user click events and other logs are kept in CSV files to avoid high loading time. The data fetched from web APIs use XML or JSON formats. The complex queries might need to join various types of data from different sources to gain knowledge from data. The processing of such heterogeneous data in real-time is crucial for many applications \cite{Puiu_Barnaghi_Member_Tonjes_Kumper_Ali_Mileo_Parreira_Fischer_Kolozali_et_al_2016}. 

The traditional way of processing heterogeneous raw data is complex and resource consuming. Conventionally, developers write extract, transform, and load (ETL) codes to process all types of raw data files into a single database format \cite{Watson_Das_Ray_2021}. The ETL operations increased the data to query time. The delays might not be acceptable for applications that need real-time query processing on streaming and existing historical data. The existing data source formats might change over time. Such cases necessitate modification of the ETL codes for the smooth running of applications. Therefore accessing \& processing heterogeneous data from various sources is challenging. 

The in-situ engines should access most formats and perform queries without loading the data into a single database format. Hybrid systems consisting of in-situ engines and DBMS have been proposed to handle raw and databases \cite{Abouzied_Abadi_Silberschatz_2013}, \cite{Cheng_Rusu_2015}. However, using multiple systems complicates the handling of data. Therefore, hybrid systems having in-situ engines as extensions have been developed to handle raw and binary data using the standard query language SQL \cite{Alagiannis_Borovica_Branco_Idreos_Ailamaki_2012a}, \cite{Witkowski_Colgan_Brumm_Cruanes_Baer_2011}, \cite{Patel_Bhise_2019}. Another work proposed using just-in-time operators to execute queries on data sources having different data formats like CSV, JSON, XML, and RDBMS \cite{Karpathiotakis_Manos_Ioannis_Alagiannis_Thomas_Heinis_Miguel_Branco_2015}. Raw data from different sensors or sources have multiple formats and data generation speeds. Different data sizes pose a statistical heterogeneity issue for storage in relational databases. ExDRa optimizes access to these federated raw data sources \cite{Baunsgaard_Boehm_Chaudhary_Derakhshan_GeiBelsoder_Grulich_Hildebrand_Innerebner_Markl_Neubauer_et_al_2021}. 

A technique discussed caching mechanisms for JSON \& CSV data considering their reading, parsing, and caching costs \cite{Azim_Karpathiotakis_Ailamaki_2017}. The efficient caching management helped reduce query time by 19-75\%. Most query engines are built for general query processing tasks, which are not optimized to process different types of queries on heterogeneous datasets. Proteus query engine uses code generation techniques to write specialized code for faster execution of each query on CSV, JSON, and database formats \cite{Karpathiotakis_Alagiannis_Ailamaki_2016}. The online sampling and aggregation technique on CSV and FITS format data is discussed in a paper \cite{Cheng_Zhao_Rusu_2017}. The Hierarchical Data Format version 5 HDF5 is an open-source file format that stores large, complex, heterogeneous raw data. A work demonstrated querying raw data of scientific simulations stored in HDF5 \& XDMF formats \cite{Silva_Leite_Camata_de_Oliveira_Coutinho_Valduriez_Mattoso_2017}. Many research papers demonstrated partitioning techniques on CSV, JSON, FITS, or binary data formats to distribute data among database and raw formats to improve query execution using hybrid systems\cite{Zhao_Cheng_Rusu_2015c}, \cite{Patel_Yadav_Bhise_2021}, \cite{Patel_Bhise_2022}. 
However, fewer techniques likes WSAC\cite{Patel_Yadav_Bhise_2021} and QCA\cite{Patel_Bhise_2022} allow executing join queries on data existing in CSV \& database formats. This helps in reducing DLT and replication. It also allows reusing processed data for partially covered queries.

\subsection{Analytics on Raw Data} \label{SS_Analytics}

Analytical query processing is a core part of most applications to gain knowledge from massive data. Analytical queries need to access entire columns to provide results of sum, average, and other aggregation queries. In-situ engines \& traditional row store DBMS need to access the complete file or dataset to extract the required columns, increasing query time \cite{Witkowski_Colgan_Brumm_Cruanes_Baer_2011}, \cite{Reus_2013}. On the other hand, the response time of online analytical processing OLAP queries is much faster in column stores DBMS. However, column stores  DBMS take more time to load data due to the presence of sorting \& compression operations \cite{Abadi_Madden_Hachem_2008}. Moreover, tuple reconstruction time is high due to its columnar storage architecture \cite{Boissier_Spivak_Meyer_2017}. Traditionally, most applications use hybrid transactional and analytical processing HTAP systems to answer OLTP and OLAP queries faster. However, these HTAP systems require additional time to load data in multiple database systems \cite{Sirin_Dwarkadas_Ailamaki_2021}. This section discusses techniques that aim to find efficient ways of processing raw data required by analytical queries. 

Column stores are faster because they store column data together on disks. The similarity of data allows better compression, which reduces the size. Due to data compression, the main memory usage and IO accesses are much less in column stores. Column stores also use multiple techniques like vectorized query processing, invisible joins, and late materialization to answer queries faster \cite{Abadi_Madden_Hachem_2008}, \cite{Abadi_Boncz_Harizopoulos_2009}, \cite{Stonebraker_Abadi_Batkin_Chen_Cherniack_Ferreira_Lau_Lin_Madden_ONeil_et_al_2018}. On the other hand, the in-situ engines have to parse each record line from the raw file and perform tokenizing and data type conversion tasks. A technique proposed to reduce the data parsing time by filtering unwanted data based on the data selection of the query \cite{Palkar_Abuzaid_Bailis_Zaharia_2018}. Main-memory caching and indexing of required data columns can improve response times for future analytical queries \cite{Azim_Karpathiotakis_Ailamaki_2017}, \cite{Olma_Karpathiotakis_Alagiannis_Athanassoulis_Ailamaki_2017}. However, large datasets cannot fit entirely in the main memory. 
The reparsing persists for most main memory dependent techniques. Therefore, data needs to be loaded into column stores for faster processing as multiple OLAP queries might require the same data columns. The loading process is more time consuming in column stores than in row stores. Therefore, incremental and partial loading techniques have been developed to reduce upfront data loading time \cite{Idreos_Alagiannis_Johnson_Ailamaki_2011}, \cite{Ivanova_Kersten_Manegold_2012}, \cite{Abouzied_Abadi_Silberschatz_2013}, \cite{Cheng_Rusu_2015}, \cite{Zhao_Cheng_Rusu_2015c}, \cite{Patel_Bhise_2022}. The techniques have already been discussed in sections \ref{s_3_2_1_Incremental_Loading} \& \ref{s_3_2_2_Partial_Loading}.The Data Vaults cached columns in array structures to process OLAP queries faster in main memory, and incremental loading of columns in MonetDB \cite{Ivanova_Kersten_Manegold_2012}. Another work proposed a Skipper framework for latency insensitive analytical query processing over historical data stored in cold storage devices \cite{Borovica_Gajic_Appuswamy_Ailamaki_2016}. Cold storage devices are not always online to save energy. The technique proposed grouping queries and scheduling cold storage devices to reduce wait time. 

\subsection{Machine Learning Techniques for Raw Data} \label{SS_ML}

This section covers machine learning and other techniques proposed to address sampling, summarizing, and deleting stored data without losing the collected knowledge and other issues. 

ML techniques have been applied to aggregation, sampling, query approximation, resource management, and other tasks to process stored raw data \cite{Cheng_Zhao_Rusu_2017,Shaikhha_Schleich_Ghita_Olteanu_2020}. ML techniques have been applied to heterogeneous federated raw data for cleaning, preprocessing, and solving statistical heterogeneity challenges \cite{Baunsgaard_Boehm_Chaudhary_Derakhshan_GeiBelsoder_Grulich_Hildebrand_Innerebner_Markl_Neubauer_et_al_2021}. The sampling techniques process only a chunk of raw data files to approximate query results with error prospect \cite{Li_Wen_Yuan_2018}. The approximate query processing AQP systems process only sampled chunks from the original dataset, reducing hardware resource requirements. The query execution time \& result accuracy can be controlled by changing the chunk sizes of samples. 

Y. Cheng et al. have proposed keeping track of accessed samples from files and building bi-level indexes to store summaries \& avoid repetitive conversion \cite{Cheng_Zhao_Rusu_2017}. A paper estimated density and aggregation-attribute values using ML models to build a light, accurate and fast AQP system \cite{Ma_Shanghooshabad_Almasi_Kurmanji_Triantafillou_2021}. This work does not focus on the sampling and visual exploration techniques that work directly on raw data because a majority of techniques were covered in the recent survey paper \cite{Alvarez_Ayllon_Palomo_Duarte_Dodero_2018}. The automatic summarization and deletion of raw data while retaining extracted knowledge techniques are in their initial stages \cite{Milo_2020}. Another work proposes identifying resource requirements of workload queries using a neural network based technique to allocate minimal Physical Machines PMs to complete the query processing tasks \cite{Saxena_Singh_2021}. 
Y. Li et al. have proposed and trained a deep cost model named Resource-Aware Attentional LSTM model (RAAL)  using historical data of queries executed utilizing different amounts of RAM resources to find the best query plans which can execute the workload faster \cite{Li2022}. Section \ref{SS_CLoud_Systems} discusses techniques for cloud systems, where researchers have used ML techniques to reduce resource utilization costs and execute a query faster using optimal resources \cite{PATEL_Qiao_Jindal_BAG_SEN_Curino_2021,Pimpley_Li_Sen_Srinivasan_Jindal_2022,Li2022}. 

\subsection {Resource Utilization} \label{SS_RU}

Resources are the fundamental requirement to process any task on data. The speed and efficiency of resources directly impact the performance of any data processing task. This section discusses techniques which proposed to optimize at least one out of three core hardware resources. 1) CPU: that processes the operations on data, 2) Main Memory: caches the data for faster processing. 3) Storage devices: IO speeds of the storage devices determine the time to read/write raw files or databases to and from permanent storage. Most techniques try to reduce workload execution time, which is essentially the CPU time required to process the data. Resource utilization is a common point where all the proposed techniques can be compared and understood in depth. 

Researchers primarily use the following three methods or combinations to complete query tasks to get results fasters. 1) Reduce the operations to be done on the data. 2) Reduce the volume of data to be processed. 3) Efficient utilization of available resources. The data caching \& loading techniques reduce the operations on data at query time by reusing the processed data. The techniques falling in the second category try to balance the query response time and accuracy of results by processing only sampled chunks or relevant partitions from massive data. The third way tries to utilizes modern hardware to process the data faster to reduce workload execution time. 


W. Zhao et al. \cite{Zhao_Cheng_Rusu_2015c} and M. Patel et al. \cite{Patel_Yadav_Bhise_2021} have proposed techniques that combine the above-mentioned three methods for various application requirements. These techniques achieve faster query response times by partitioning raw data based on available storage resources. Indexing, data partitioning, blocking, and skipping techniques reduce the operations \& volume of required data at query time with the overhead of data preprocessing. Similarly, sorting, reorganizing, and building lookup tables or summary tables help retrieve specific data with minimal effort. However, these data preprocessing techniques need to access and arrange all the data in advance at least once. Researchers have proposed incremental sorting and indexing of data for traditional systems to exploit processed data or idle resources during query execution time to reduce upfront resource requirements \cite{Halim2012,Graefe_Idreos_Kuno_Manegold_2011,Harbi_Abdelaziz_Kalnis_Mamoulis_2015,Idreos_Manegold_2012,Petraki_Idreos_Manegold_2015,Shanbhag_Lu_Madden_2016}. Researchers have been analyzing resource utilization patterns to propose data processing techniques \cite{Patel_Yadav_Bhise_2021,Tang_Byna_Dong_Koziol_2020,Viswanathan_Jindal_Karanasos_2018,Zhao_Cheng_Rusu_2015c}.

Cloud platforms incur costs based on utilization of CPUs, storage, up-time, and database services. More resources are required to accommodate faster responsiveness and adaptiveness to the growing size of application datasets or users. It has been observed that only 25-50\% of CPU cycles were utilized at data centers \cite{Ailamaki_2015}. 
This section discusses techniques that consider resource utilization during raw data processing.
The following subsection discusses the technique and tools researchers have used to process raw data efficiently.

\subsubsection{Resource Monitoring } \label{SS_RM}

Monitoring resource utilization patterns of different DBMSs found bottlenecks in the raw data loading process \cite{Dziedzic_Karpathiotakis_Alagiannis_Appuswamy_Ailamaki_2017}. The paper analyzed the CPU and IO resource utilization of four DBMS and explored the possibility of improving data loading time. The analysis established that changing IO devices from hard disk HDD to solid state drive SSD or main memory file system RAMFS can significantly improve the data loading time. 
Y. Cheng et al. observed that IO bandwidth is underutilized when cached raw data is being processed by CPU.  SCANRAW monitored resource utilization patterns to load the small chunks of raw data in parallel to utilize idle CPU \& IO resources \cite{Cheng_Rusu_2015}.
Main memory caching techniques discussed earlier in section \ref{s_1_2_Main_Memory_Caching} also require monitoring RAM resource utilization to configure existing data eviction policies or develop new ones \cite{Azim_Nadeem_Ailamaki_Polytechnique_2018,Tang_Byna_Dong_Koziol_2020}. A work proposed to utilize 50\% RAM to cache summaries of dataset partitions \cite{Tang_Byna_Dong_Koziol_2020}. Thus, monitoring resource utilization is crucial in understanding raw data processing \& developing novel techniques. 

\subsubsection{ 	Resource Monitoring Tools	} \label{SS_RM_Tools}

This subsection discusses frequently used resource monitoring tools to identify resource utilization during raw data processing. The operating systems like Linux and Windows provide \textit{System Monitor} and \textit{Task Manager} applications having detailed GUI interfaces to display utilization of all essential hardware resources like CPU, RAM, \& IO. However, analysis of the GUI needs to be done manually due to limited data export features. Therefore, \textit{top, iotop, sar, iosnoop} tools are used to monitor and analyze the resource utilization information in textual format \cite{Dziedzic_Karpathiotakis_Alagiannis_Appuswamy_Ailamaki_2017,Borovica_Gajic_Idreos_Ailamaki_Zukowski_Fraser_2018,Boissier_Meyer_Uflacker_Tinnefeld_2015}. The textual format also allows easy filtering and faster storage in CSV format. The filtering process limits resource monitoring output size and facilitates easy analysis.

\begin{table*}[htbp]
\caption{Resource Utilization Tool Details}
\label{Table_2_Resource_Utilization_Tool_Details}
\renewcommand{\arraystretch}{2}
\begin{tabular}{|P{0.015\linewidth }|P{0.18\linewidth }|P{0.12\linewidth }|c|c|P{0.05\linewidth }|P{0.10\linewidth }|P{0.10\linewidth }|P{0.06\linewidth }|} 
\hline

\multirow{2}{*}{\#} & \multirow{2}{1cm}{\centering \textbf{Tool Name}} & \multirow{2}{1.5cm}{ \centering \textbf{Tool Type and OS}} & \multicolumn{3}{c|}{\textbf{Resources Monitored}} & \multirow{2}{2cm}{\textbf{Tracks Individual Processes }} & \multirow{2}{1.2cm}{\textbf{Over-head (CPU\%)}} & \multirow{2}{1cm}{\textbf{Inter-face}} \\ \cline{4-6}
 & & & \textbf{CPU} & \textbf{RAM} & \textbf{IO} & & & \\ \hline

{1}  & \textit{\textbf{System Monitor \cite{GNOME}}}    & {Linux App.}    & {Yes} & {Yes} & {Yes} & {Yes}                         & {2-10\%}                        & {GUI}            \\ \hline
{2}  & \textit{\textbf{Task Manager \cite{Task_Manager}}}      & {Windows App.}  & {Yes} & {Yes} & {Yes} & {Yes}                         & {2-10\%}                        & {GUI}            \\ \hline
{3}  & \textit{\textbf{top{\cite{top}}, htop{\cite{htop}}}} & {TC - Linux} & {Yes} & {Yes} & {No}  & {Yes}                         & {\textless{}1\%}                & {Text}           \\ \hline
{4}  & \textit{\textbf{Iotop {\cite{iotop}}}}            & {TC - Linux} & {No}  & {No}  & {Yes} & {Yes}                         & {\textless{}1\%}                & {Text}           \\ \hline
{5}  & \textit{\textbf{VmStat {\cite{vmstat}}}}           & {TC - Linux} & {Yes} & {Yes} & {Yes} & {No}                          & {\textless{}1\%}                & {Text}           \\ \hline
{6}  & \textit{\textbf{Sar {\cite{sar}}}}              & {TC - Linux} & {Yes} & {No}  & {No}  & {No}                          & {\textless{}1\%}                & {Text}           \\ \hline
\end{tabular}
\end{table*}

Table \ref{Table_2_Resource_Utilization_Tool_Details} shows some of the frequently used resource monitoring tools. Operating systems like Linux and Windows provide \textit{System Monitor}\cite{GNOME} and \textit{Task Manager}\cite{Task_Manager} applications with advanced graphical user interfaces GUI for visual analysis of resources utilized by individual processes and total utilization. However, these tools required 2-10\% of CPU resources to run the application. The \textit{top}\cite{top} and \textit{htop}\cite{htop} tools track CPU \& RAM resources utilized by individual processes. 
The \textit{iotop} tool provides data read/write the information of individual processes and overall data r/w \cite{iotop}.  Tools like \textit{VmStat} provide total utilization of all resources \cite{vmstat}. \textit{Sar} tool provides CPU resource utilization by default \cite{sar}. However, advanced options allow tracking queue length, network statistics, disk blocks, page faults, and other memory statistics in pages per sec unit. The above discussed Linux tools are open source. They can be installed and used using Terminal Commands (TC) for most Linux systems. 

Existing tools cannot identify resources used by each data processing task without a proper framework. 
The subsections \ref{optimize_RU} and \ref{max_RU} discuss techniques that optimize required resources and maximize utilization of resources by analyzing resource utilization patterns of different workload tasks.

\subsubsection{Hardware Resource Advancements }
This section discusses recent hardware advancements that can be explored to improve raw data query processing.
Moore had proposed a law in 1965 that stated the components on integrated circuits would double every year, which later was updated to every two years in 1975 \cite{Moore_1975}. The statement can be applied to transistors used in processor cores of the CPU, RAM and storage devices. It coveys that the data processing capacity would double as the size of transistors reduces to half. Moore's law has stood true for over 57years. However, silicon based transistors have reached their minimal size limit \& cannot be reduced further due to the quantum tunneling issue. 

The multi-core CPUs were proposed almost two decades ago to increase the processing power, which did not require reducing the transistor size \cite{Warnock_Keaty_Petrovick_Clabes_Kircher_Krauter_Restle_Zoric_Anderson_2002}. However, throughput drop limits the number of cores that can be added to a processor \cite{Edwards_2021}. Specialized hardware accelerators like GPU can increase the speed of performing specific tasks like partitioning, hashing, and analytical query processing \cite{Edwards_2021,Wu_Polychroniou_Barker_Kim_Ross_2014}. 3D(three-dimensional) integration of silicon transistors or carbon nanotubes is being experimented with to increase the number of transistors \cite{Carbon_nanotube_transistors_MIT,Dragoman_Dragoman_2021,Carbon_nanotubes_ready_to_take_torch_from_silicon}. Graphene based mixed carbon nanotube bundle (MCNTB) interconnections are being experimented with to replace copper based interconnections in high performance integrated circuits (ICs) at Nanoscale nodes \cite{Pathade_Agrawal_Parekh_Kumar_2021}. 

Similarly, the latest DDR5 SDRAM (Double Data Rate 5 Synchronous Dynamic Random Access Memory) speed has been doubled compared to its predecessor, DDR4 \cite{DDR5_Memory_Specification}. The permanent storage devices like Flash and Solid State Drives SSDs are built with NVMe Non-Volatile Memory Express protocols. These devices have increased the data read/write speeds up to 33 times \& reduced power consumption by ~66.6\% compared to Magnetic Hard Disks HDDs \cite{Na_Lee_Lee_Cho_Lee_Yang_Song_Kavala_Kim_Jang_et_al__2021,Riggs_Tufail_Parvez_Sarwat_2020}. The RAM and SSD use transistors for data storage. Therefore, future advancements in transistors will improve all three core resources. 
M. Boissier et al. have observed that buying latest storage hardware can reduce overall operational costs for applications having high bandwidth requirements \cite{Boissier_Meyer_Uflacker_Tinnefeld_2015}. A recent survey paper by A. Katal et al. classified techniques for modern hardware that can be used to reduce energy utilization in cloud data centers \cite{Katal2022}. 

The next generation of hardware technology seems promising. Though it must be noted that processing power has only doubled every two years, while data volumes are doubling every year \cite{Earthdata_Cloud_Evolution_Earthdata}. It is also not practical to buy new hardware with every advancement in hardware technology due to the high cost of new hardware.
The distributed setup brings new challenges in handling hardware failure, inter-node communication delays, and security concerns. The replication of data can make distributed systems fault-tolerant and reduce communication delays. However, the number of required resources increases with replication and low latency requirements. The distributed environment also consists of new and old hardware bought over time. Therefore, resource aware optimization techniques are required that can effectively utilize existing resources. Resource utilization needs to be minimized to reduce hardware costs while processing required data. At the same time, maximization techniques are needed to utilize existing modern hardware resources efficiently to minimize the data to result time \cite{Katal2022}.

\subsubsection{Optimization of Resource Utilization }\label{optimize_RU}
Extracting data from raw files is the first step of processing raw data. Many techniques reduce parsing time by imposing high main memory resource requirements \cite{Alagiannis_Borovica_Branco_Idreos_Ailamaki_2012a}. F. Henze et al. have developed SheetReader for memory efficient processing of CSV and spreadsheet files \cite{Henze_Gavriilidis_Zacharatou_Markl_2022}. Most techniques try to reduce overall resource utilization and workload execution time by processing only required data. One way of finding required data is to analyze the workload. Workload aware incremental loading, upfront loading, indexing, and caching techniques have been developed to process raw datasets efficiently  \cite{Abouzied_Abadi_Silberschatz_2013,Cheng_Rusu_2014,Olma_Karpathiotakis_Alagiannis_Athanassoulis_Ailamaki_2020}. The incremental loading  \ref{s_3_2_1_Incremental_Loading} and partial loading  \ref{s_3_2_2_Partial_Loading} sections discuss workload aware techniques that benefit by loading only required data  \cite{Abouzied_Abadi_Silberschatz_2013,Cheng_Rusu_2015,Zhao_Cheng_Rusu_2015c,Patel_Yadav_Bhise_2021,Patel_Bhise_2022}.

It has been observed that raw data loading tasks can be divided into two parts. First, the IO intensive tasks read large amounts of raw data from storage devices and write the processed data back. Second, the CPU intensive tasks include parsing, tokenizing, data types conversions, compression, and indexing tasks. Research on data loading has shown that the data loading process's primary bottleneck is its storage devices \cite{Dziedzic_Karpathiotakis_Alagiannis_Appuswamy_Ailamaki_2017}. 
The experiments showed that concurrent access to disk storage devices leads to slower parallelization performance. Therefore, sequential data access is advised during IO intensive tasks for HDD storage devices. 

Many companies have stored historical data in cold storage to reduce data retaining costs. The cold storage is made from HDDs or magnetic tapes that are not always online to save electricity costs. Accessing data from cold storage is very slow as you have to wait for the required device to come online. R. Borovica-Gajic et al. have proposed aggregation of queries, scheduling cold devices, and priority scheduling of subquery plans based on cached data to improve the response times  \cite{Borovica_Gajic_Appuswamy_Ailamaki_2016}. The sampling and approximation techniques can also provide results faster with reduced utilization of resources, but these results may have an accuracy factor of less than 100\% \cite{Alvarez_Ayllon_Palomo_Duarte_Dodero_2018,Cheng_Zhao_Rusu_2017}. 
S. Maroulis et al. have also proposed to build resource aware indexes based on the visual exploration of raw dataset by users \& avoid processing entire dataset \cite{Maroulis_Bikakis_Papastefanatos_Vassiliadis_Vassiliou_Maroulis_Bikakis_Papastefanatos_Vasssiliadis_2022}. 
A. Pimpley et al. have observed that most default resource allocation strategies were over-allocating or under-allocating resources \cite{Pimpley_Li_Sen_Srinivasan_Jindal_2022}. Therefore, they proposed considering historical resource utilization data points of frequent queries to allocate optimal resources to execute the given query. The workload aware cost-based data partitioning techniques can also help in reducing resource utilization, which is discussed in the following section \cite{Olma_Karpathiotakis_Alagiannis_Athanassoulis_Ailamaki_2017,Olma_Karpathiotakis_Alagiannis_Athanassoulis_Ailamaki_2020,Padiya_Bhise_2017,Vasani_Pandey_Bhise_Padiya_2013,Zhao_Cheng_Rusu_2015c}.

\subsubsection{Cost based Resource Utilization }
W. Zhao et al. \cite{Zhao_Cheng_Rusu_2015c}, T. Azim et al. \cite{Azim_Karpathiotakis_Ailamaki_2017}, and M. Patel et al. \cite{Patel_Yadav_Bhise_2021} have proposed cost-based techniques to find the best partition of the dataset for caching or loading based on workload analysis for limited RAM or storage resources. The reactive caching technique considers reading, parsing, and caching data costs of nested and tabular formats to decide which data format to cache for better query performance \cite{Azim_Karpathiotakis_Ailamaki_2017}. The cost function in another work calculates query processing costs by comparing raw data access costs with the cost of database access, including loading time to find the best attributes for data loading \cite{Zhao_Cheng_Rusu_2015c}. Another work tries to utilize the memory budget more accurately for efficient processing of workload \cite{Patel_Yadav_Bhise_2021}. The cost function compares actual storage space requirements of workload query attributes to fit most query attributes in a given storage budget. 
A. Raza et al. have approached the assignment of resources in HTAP system as a scheduling problem \cite{Raza_Chrysogelos_Anadiotis_Ailamaki_2020}. The proposed technique scheduled resources between OLAP and OLTP engines to improve OLAP performance by 50\% while maintaining a small drop in OLTP throughput. CE-Storm calculates resources usage cost, energy cost, and communication costs in cost-efficient scheduling algorithm for Storm system to allocate resources for streaming data processing tasks and release or shutdown Virtual Machines(VMs) to reduce costs for cloud \cite{Li_Hongjian2022}. 

\subsubsection{	Maximizing Resource Utilization} \label{max_RU}
This section discusses techniques that increase utilization of existing hardware resources to process application workload faster. Most techniques try to maximize the utilization of one or more hardware resources using static or dynamic resource allocation and task scheduling techniques. Traditional DBMS systems are optimized to utilize maximum IO bandwidth in the data loading process \cite{Dziedzic_Karpathiotakis_Alagiannis_Appuswamy_Ailamaki_2017}. The parallel loading of data cannot reduce the DLT for disk based storage devices. The work stated that changing slower IO devices with faster SSD, NVME, or main memory can reduce the DLT. Faster data loading techniques for main memory databases have been developed that utilize faster IO devices and multiple CPU cores to improve DLT \cite{Muhlbauer_Rodiger_Seilbeck_Reiser_Kemper_Neumann_2014}.  Researchers have also proposed horizontal partitioning of scientific datasets into smaller chunks and processing them in parallel to distribute workload and maximize utilization of multi-cores CPUs in distributed environment \cite{Colombo_Vandelli_2012,Mamoulis_2008,Silva_Leite_Camata_de_Oliveira_Coutinho_Valduriez_Mattoso_2017,Tang_Byna_Dong_Koziol_2020,Watson_Das_Ray_2021}. Researchers proposed monitoring the IO and CPU resource utilization and scheduling raw data loading tasks to maximize utilization of available resources\cite{Cheng_Rusu_2014,Cheng_Rusu_2015}. 

Main memory caching techniques discussed in section \ref{s_1_2_Main_Memory_Caching} increase the main memory utilization to reduce WET \cite{Azim_Karpathiotakis_Ailamaki_2017}. Another work proposed to cache the summaries of data partitions utilizing 50\% main memory \cite{Tang_Byna_Dong_Koziol_2020}. The cached summaries identified which partitions are useful for query and executed sub queries on all relevant nodes to reduce the QET of a single query. However, partitioning a single query on multiple nodes requires merging intermediate results to produce final results \cite{Tang_Byna_Dong_Koziol_2020}. Therefore, most techniques execute multiple queries on multiple CPU cores to reduce overall WET \cite{Silva_Leite_Camata_de_Oliveira_Coutinho_Valduriez_Mattoso_2017}. DaskDB distributes join operations of multiple partitions to multiple cores to maximize CPU utilization \cite{Watson_Das_Ray_2021}. DaskDB also caches the processed data and intermediate results to improve query performance maximizing RAM utilization. It used distributed index join algorithm and a novel distributed learned index to improve join performance for sorted and unsorted partitions. A most recent work by M. Patel et al. proposed to allocate maximum available resources to complex queries by analyzing the availability of resources in real-time to reduce QET \cite{Patel_Bhise_2023_MUAR}. 

Another work utilized GPUs to execute join operations in parallel for large queries \cite{EPFL_Mageirakos_Ailamaki_2022}. For a multi-node setup, resource allocation strategies try to balance workload evenly to maximize utilization of all available resources \cite{Saxena_Singh_2021,Pandat_Gupta_Bhise_2021}. 
Y. Li et al. \cite{Li_Katsipoulakis_Chandramouli_Goldstein_Kossmann_2017} and C. Ge et al. \cite{Ge_Li_Eilebrecht_Chandramouli_Kossmann_2019} have also developed two-pass, Mison, and speculative parsing techniques to parallelize file parsing using multi-core CPU systems. D. Saxena et al. have been using machine learning techniques to predict the resources required by workload and assign minimum hardware resources where their utilization can reach 100\% reducing application running costs \cite{Saxena_Singh_2021}. Similarly, machine learning techniques were proposed to allocate maximum RAM resources to frequent queries to reduce QET \cite{PATEL_Qiao_Jindal_BAG_SEN_Curino_2021,Li2022}. 

Techniques that consider combination of resource optimization and maximization techniques are scarce \cite{Zhao_Cheng_Rusu_2015c,Patel_Bhise_2022}. Moreover, many resource optimization and maximization techniques cannot be used in conjunction.

\subsubsection{	Cloud based Systems} \label{SS_CLoud_Systems}
Cloud service providers like Amazon, Google, and Microsoft provide cloud services with various pay-as-you-use models. The most relevant two models are serverless, and server resource reservation. The serverless query execution services act like in-situ processing on raw files which do not require managing database servers. Amazon web services like Athena and Redshift provide services to query raw files using SQL \cite{Athena,AWS}. Google big query also allows executing SQL queries on datasets with the main memory caching option \cite{BigQuery_Cloud_Data_Warehouse_Google_Cloud}. The bill generation is based on the queries executed by users on the dataset. This service does not provide any dedicated infrastructure to users. Therefore, this service is known as a serverless.

Modern applications need to store data, install specific software, and run business logic code, which serverless services cannot fulfill. Therefore, cloud service providers allow renting servers where organizations or companies can deploy their applications. The companies use cloud resources to reduce the initial hardware investment costs. Cloud service providers propose that the cloud is cheaper than managing in-house servers when maintenance costs are considered \cite{Lesser_2017}. Cloud services calculate costs based on resource utilization preferences selected by users. For example, reserving dedicated or private server resources costs 2.4x more than a shared resources model. In addition, cloud services provide virtually unlimited scaling facilities to handle peak loads. The cost of additional resources gets calculated based on the time and amount of resources used. The unpredictable nature of required resources of ad-hoc queries leads to issues like excess power consumption, resource wastage, performance \& Quality-of-Service (QoS) degradation \cite{Saxena_Singh_2021}. Therefore, researchers have been trying to reduce the application running costs for cloud based systems. The primary difference between cloud and in-house resources is that in-house resources are limited and cannot be increased in real-time. However, most optimal resource allocation techniques can be applied to cloud based and in-house systems with minor changes.   

Researchers have proposed different techniques for various cloud configurations like virtual machines, containers, or serverless. Researchers noticed that the default resources allocation strategies of cloud service providers are inaccurate and incur more costs to users \cite{Jyothi_Curino_Menache_Narayanamurthy_Tumanov_Goiri_Krishnan_Kulkarni_Rao_Yaniv_et_al__2016,Wu_Jindal_Amizadeh_Patel_Le_Qiao_Rao_2018}. A technique proposed to provide sufficient resources to frequent queries considering its earlier performance while allocating minimum resources to new queries to reduce overall cost \& WET \cite{PATEL_Qiao_Jindal_BAG_SEN_Curino_2021}. 
L. Viswanathan et al. have proposed considering the resource configurations during query planning to allocate resources accurately \cite{Viswanathan_Jindal_Karanasos_2018}.
A performance characteristic curve PCC of a query allows allocating different resources to minimize overall cost \cite{Siddiqui_Jindal_Qiao_Patel_Le_2020,Pimpley_Li_Sen_Srinivasan_Jindal_2022}. This PCC curve is then analyzed to create a cost efficient resource allocation plan to execute queries. A similar work proposed to predict the execution costs of query plans for different values of RAM resources and choose the fastest to improve query performance for cloud-based Spark SQL systems \cite{Li2022}.

D. Saxena et al.  are trying to accurately estimate the number of resources required to complete a given workload by allocating minimum possible virtual machines by training ML models \cite{Saxena_Singh_2021}.  A work distributed available resources between OLAP and OLTP tasks to moderate overall workload execution time. The developed technique reduced OLAP QET by 50\% by maintaining a small and controlled drop in OLTP throughput \cite{Raza_Chrysogelos_Anadiotis_Ailamaki_2020}. A tutorial paper discusses the challenges of applying machine learning techniques for DBMS tuning or allocating resources for different data processing tasks at different levels, i.e., query-level, session-level, and system-level \cite{Li_Zhou_Cao_2021}. A survey paper on resource scheduling for cloud \& fog shows that 27\% of cited papers address resource utilization issues \cite{Rahimikhanghah2022}. It clearly shows that resource utilization topic is getting considerable attention from the research community. 


\section{
	Summary of Research Issues} \label{s_3_11_Summary_of_Research_Issues}
	
This section summarizes the literature survey to find important open research areas that do not have a proven correct solution. Table \ref{Table_3_Summary_of_Research_Issues} summarizes the literature survey to describe each category's solved and unsolved issues. 

\begin{table*} [htbp] 
\caption{Summary of Research Issues}
\label{Table_3_Summary_of_Research_Issues}
\begin{tabular}{{|p{0.03\linewidth }|p{0.12\linewidth }|p{0.15\linewidth }|p{0.125\linewidth }|p{0.225\linewidth }|p{0.2\linewidth }|}}

\hline
\textbf{\#} & \textbf{Research Issues}                 & \textbf{Objective}                                          & \textbf{Techniques}                                                                                                                 & \textbf{ Solved Issues}                                                                        & \textbf{Unsolved Issues}                                                                                         \\ \hline
1           & \textbf{In-situ Processing  \cite{Alagiannis_Borovica_Branco_Idreos_Ailamaki_2012a, Karpathiotakis_Manos_Ioannis_Alagiannis_Thomas_Heinis_Miguel_Branco_2015,Olma_Karpathiotakis_Alagiannis_Athanassoulis_Ailamaki_2017, Palkar_Abuzaid_Bailis_Zaharia_2018, Chaiken_Jenkins_Larson_Ramsey_Shakib_Weaver_Zhou_2008,Reus_2013,Witkowski_Colgan_Brumm_Cruanes_Baer_2011,Li_Katsipoulakis_Chandramouli_Goldstein_Kossmann_2017,Ge_Li_Eilebrecht_Chandramouli_Kossmann_2019,Ivanova_Kersten_Manegold_2012,Azim_Karpathiotakis_Ailamaki_2017,Azim_Nadeem_Ailamaki_Polytechnique_2018,Anagnostou_Olma_Ailamaki_2017, Date_Information_2016}}      & Query raw data without loading.                             & No Loading 
 & No data loading, No replication, requires less storage, Reduce data to result time. & Reparsing.                                                                                                        \\ \cline{4-6} 
            &                                          &                                                             & Main Memory Caching  & Moderated reparsing \& improve QET by caching processed data.                                              & Efficient caching of multi-format data.                                                                           \\ \hline
2           & \textbf{Raw Data Loading\cite{Zhao_Cheng_Rusu_2015c, Abouzied_Abadi_Silberschatz_2013,Jain_Padiya_Bhise_2017, Cheng_Rusu_2015,Patel_Bhise_2019,Patel_Bhise_2022, Patel_Yadav_Bhise_2021,Borovica_Gajic_Appuswamy_Ailamaki_2016,Stoica_Radu_Justin_J_Levandoski_2013,Ivanova_Kersten_Manegold_2012, Muhlbauer_Rodiger_Seilbeck_Reiser_Kemper_Neumann_2014, Dziedzic_Karpathiotakis_Alagiannis_Appuswamy_Ailamaki_2017, Kim_Lee_Kim_Moon_2018, Date_Information_2016}}                & Store processed data to reduce the reparsing.               & Incremental Loading  &  Loading required data in chunks, Eliminate Reparsing, Improve QET.                       & Prone to load entire dataset, Requires more time \& resources.                                        \\ \cline{4-6} 
            &                                          &                                                             & Partial loading  & Prevent loading of entire dataset while reducing WET, Low DLT, Improve QET for frequent queries.             & Partitioning dataset for hybrid systems is NP-hard \cite{Zhao_Cheng_Rusu_2015c}. \\ \hline
3           & \textbf{Approximate Query Processing  \cite{Vitter1985_Random_sampling, Datar2002_SLIDING_WINDOWS, carbone2015apache, Chaudhuri2017_AQP_No_Silver_Bullet, Li2018_AQP_What_New}}    &   Real-time fast responses.    & sampling algorithms, sketches, histograms, wavelets, synopses, sliding window, and online aggregation techniques  & Explore random or specific chunks of the dataset. Faster responses at the cost of accuracy. Real-time analysis of current data.                   & Approximate Answers: Results are not 100\% accurate.                                                              \\ \hline
4           & \textbf{Interactive Data Exploration \cite{Alvarez_Ayllon_Palomo_Duarte_Dodero_2018, Bikakis_Maroulis_Papastefanatos_Vassiliadis_2018, Maroulis_Bikakis_Papastefanatos_Vassiliadis_Vassiliou_2021, Maroulis_Bikakis_Papastefanatos_Vassiliadis_Vassiliou_Maroulis_Bikakis_Papastefanatos_Vasssiliadis_2022, GitHub_RawVis_In-situ_Visual_Analytics_System, Baunsgaard_Boehm_Chaudhary_Derakhshan_GeiBelsoder_Grulich_Hildebrand_Innerebner_Markl_Neubauer_et_al_2021}}    & Explore parts of the dataset needed by workload/users.      & Visual exploration of raw data  & Incremental exploration based on user inputs, Faster responses as indexes built incrementally.                    & Main-memory based caching and indexing. Reparsing.                                                             \\ \hline
5           & \textbf{Heteroge-neous Raw Data \cite{Silva_Leite_Camata_de_Oliveira_Coutinho_Valduriez_Mattoso_2017, Zhao_Cheng_Rusu_2015c, Abouzied_Abadi_Silberschatz_2013, Alagiannis_Borovica_Branco_Idreos_Ailamaki_2012a, 
Karpathiotakis_Manos_Ioannis_Alagiannis_Thomas_Heinis_Miguel_Branco_2015, 
Puiu_Barnaghi_Member_Tonjes_Kumper_Ali_Mileo_Parreira_Fischer_Kolozali_et_al_2016, Cheng_Rusu_2015,
Patel_Bhise_2019, Patel_Bhise_2022, Patel_Yadav_Bhise_2021, 
Witkowski_Colgan_Brumm_Cruanes_Baer_2011, 
Azim_Karpathiotakis_Ailamaki_2017, Baunsgaard_Boehm_Chaudhary_Derakhshan_GeiBelsoder_Grulich_Hildebrand_Innerebner_Markl_Neubauer_et_al_2021, Watson_Das_Ray_2021, Karpathiotakis_Alagiannis_Ailamaki_2016, Cheng_Zhao_Rusu_2017}}          & Query different raw data formats without loading.           & Code generation. Main memory caching.  & Developed in-situ engines that can query one or more raw formats like CSV, JSON, XML, text, or HDF5.       & Fewer open-source tools that can query all kinds of raw formats.                                                  \\ \hline
6           & \textbf{Analytics \cite{Abouzied_Abadi_Silberschatz_2013, Olma_Karpathiotakis_Alagiannis_Athanassoulis_Ailamaki_2017, Abadi_Boncz_Harizopoulos_2009, Abadi_Madden_Hachem_2008, Stonebraker_Abadi_Batkin_Chen_Cherniack_Ferreira_Lau_Lin_Madden_ONeil_et_al_2018, Palkar_Abuzaid_Bailis_Zaharia_2018, Cheng_Rusu_2015, Borovica_Gajic_Appuswamy_Ailamaki_2016,   Reus_2013, Ivanova_Kersten_Manegold_2012, Azim_Karpathiotakis_Ailamaki_2017, Kim_Lee_Kim_Moon_2018, Boissier_Spivak_Meyer_2017, Idreos_Alagiannis_Johnson_Ailamaki_2011}}                       & Faster analytics on raw data.                               & Caching and processing attributes using column stores or arrays  & Store required data into column stores, Improves QET, Reparsing eliminated or reduced.                     & Identifying hot partitions for loading and caching is challenging, Minimizing the cost of performing analytics.   \\ \hline

\end{tabular}
\end{table*}

\begin{table*} [htbp] 
\begin{tabular}{{|p{0.03\linewidth }|p{0.12\linewidth }|p{0.15\linewidth }|p{0.15\linewidth }|p{0.2\linewidth }|p{0.2\linewidth }|}}
\hline
7           & \textbf{ML on Raw \cite{Baunsgaard_Boehm_Chaudhary_Derakhshan_GeiBelsoder_Grulich_Hildebrand_Innerebner_Markl_Neubauer_et_al_2021,Cheng_Zhao_Rusu_2017,Shaikhha_Schleich_Ghita_Olteanu_2020,
Li_Wen_Yuan_2018, Ma_Shanghooshabad_Almasi_Kurmanji_Triantafillou_2021,
Milo_2020, Saxena_Singh_2021,
Li2022, PATEL_Qiao_Jindal_BAG_SEN_Curino_2021, 
Pimpley_Li_Sen_Srinivasan_Jindal_2022}}                       & Apply ML to solve aggregation, sampling, and other issues.  & Machine Learning  & Aggregation, Sampling Query approximation, and Resource management.                                              & Data aging \& deletion. Knowledge retention.                                                                      \\ \hline
8           & \textbf{Resource Monitoring \cite{Zhao_Cheng_Rusu_2015c, Cheng_Rusu_2015, Patel_Yadav_Bhise_2021, Patel2024_RAW_HF_ICEIS, Azim_Nadeem_Ailamaki_Polytechnique_2018, Dziedzic_Karpathiotakis_Alagiannis_Appuswamy_Ailamaki_2017, Tang_Byna_Dong_Koziol_2020,Viswanathan_Jindal_Karanasos_2018, Borovica_Gajic_Idreos_Ailamaki_Zukowski_Fraser_2018, Boissier_Meyer_Uflacker_Tinnefeld_2015}}             & Monitor resources of individual workload tasks.             & Integration of resource monitoring tools.  & Find the relationship between processes and resources, Obtain useful patterns, Explore tools.              & No inbuilt resource monitoring features in most DBMS.                                                             \\ \hline
9           & \textbf{Optimizing Required Resources \cite{Patel2024_RAW_HF_ICEIS,  Dziedzic_Karpathiotakis_Alagiannis_Appuswamy_Ailamaki_2017,Abouzied_Abadi_Silberschatz_2013,Cheng_Rusu_2015,Zhao_Cheng_Rusu_2015c,Patel_Yadav_Bhise_2021,Patel_Bhise_2022,Li_Hongjian2022,Pimpley_Li_Sen_Srinivasan_Jindal_2022,Rahimikhanghah2022}}   & Utilize minimal resources to complete given workload tasks. & Workload and Resource aware Partitioning \& Partial Loading & Process only required data, Reduce resource utilization, Reduce WET.                                       & Distribution of hot-cold data in single or Hybrid systems, Multi-format data management.                          \\ \hline
10           & \textbf{Maximizing Resource Utilization \cite{Patel2024_RAW_HF_ICEIS,  Azim_Karpathiotakis_Ailamaki_2017,Cheng_Rusu_2015,Silva_Leite_Camata_de_Oliveira_Coutinho_Valduriez_Mattoso_2017,Tang_Byna_Dong_Koziol_2020,Pandat_Gupta_Bhise_2021,Li2022,Rahimikhanghah2022}} & Maximize utilization of available resources to reduce WET.  & CPU, RAM \& IO resource maximization.  & Reduce WET, Efficient utilization of available resources.                                                  & Task scheduling, Resource Allocation. \cite{Singh_Bhasin_Kaveri_2021}  \\ \hline
11          & \textbf{Cloud based Systems \cite{BigQuery_Cloud_Data_Warehouse_Google_Cloud, Saxena_Singh_2021,Li2022,PATEL_Qiao_Jindal_BAG_SEN_Curino_2021,Pimpley_Li_Sen_Srinivasan_Jindal_2022,Raza_Chrysogelos_Anadiotis_Ailamaki_2020,Athena,AWS, Jyothi_Curino_Menache_Narayanamurthy_Tumanov_Goiri_Krishnan_Kulkarni_Rao_Yaniv_et_al__2016,Wu_Jindal_Amizadeh_Patel_Le_Qiao_Rao_2018, Siddiqui_Jindal_Qiao_Patel_Le_2020, Li_Zhou_Cao_2021,   Rahimikhanghah2022}}             & Cost effective scheduling and resource allocation.          & Serverless,  Cost aware Resource Allocation  & Serverless – pay per query, Pay per resources used. Reduce application running costs, No hardware ownership cost.  & Resource monitoring \& allocation of individual tasks, No inbuilt features to configure resources for each query. \\ \hline
\end{tabular}
\end{table*}

\textbf{In-situ Processing:} 
Raw data query processing techniques and tools can query raw data without loading \cite{Karpathiotakis_Manos_Ioannis_Alagiannis_Thomas_Heinis_Miguel_Branco_2015,Chaiken_Jenkins_Larson_Ramsey_Shakib_Weaver_Zhou_2008,Reus_2013,Witkowski_Colgan_Brumm_Cruanes_Baer_2011}. However, reparsing persists as all queries access unprocessed raw data from files. Main memory caching techniques can improve QET of frequent queries by caching hot partitions. But, they also suffer from reparsing for datasets larger than the main memory size. 

\textbf{
	Raw Data Loading:} 
The incremental loading technique eases the upfront resource requirement to load data by distributing loading tasks to later times. These techniques require more time and resources to load the same amount of data compared to bulk loading methods. Incremental loading techniques are also prone to load the entire dataset into DBMS. Partial  loading of frequently accessed data limits the size of loaded data. However, choosing minimum attributes that cover maximum queries is an NP-hard problem \cite{Zhao_Cheng_Rusu_2015c}.

\textbf{Interactive Data Exploration:} 
A recent survey paper stated that only one tool could satisfy all three interactive data exploration requirements of querying raw data files, accessing files distributed on multiple nodes, and responding within a few seconds \cite{Alvarez_Ayllon_Palomo_Duarte_Dodero_2018}. Therefore, extensive work needs to be done in this area to develop interactive tools satisfying various application requirements like improving result accuracy using limited resources.

\textbf{	Heterogeneous Raw Data:} 
Researchers have developed several tools that handle CSV, JSON, XML, and HDF5 formats. However, raw data processing tools are scarce that can process all types of datasets and raw formats while solving statistical heterogeneity.

\textbf{
	Analytics on Raw Data:} 
A. Abouzied \cite{Abouzied_Abadi_Silberschatz_2013}, and S. Kim et al. \cite{Kim_Lee_Kim_Moon_2018} have proposed to load raw data incrementally into column store DBMSs like monteDB and caching data in arrays to improve the performance of OLAP queries. Finding cost-efficient ways of executing OLAP queries is still open issue.

\textbf{
	Machine Learning Techniques for Raw Data:} 
Applying machine learning ML techniques to different raw data query processing problems is an emerging area. Data aggregation, deletion, knowledge retention, mining, solving statistical heterogeneity are some of the topics where researchers have been applying ML techniques.

\textbf{
	Resource Monitoring:} 
Most DBMS and in-situ engines do not provide resource monitoring capabilities due to the inherent overhead of monitoring and analysis. L. Viswanathan et al. have acknowledged that integrating resource information with query planning can improve query performance and reduce application running costs \cite{Viswanathan_Jindal_Karanasos_2018}. However, there are no standard resource monitoring frameworks or tools that can provide resources utilized by data processing tasks like data loading, query processing, sorting, and indexing.

\textbf{
	Optimizing Required Resources:} 
Utilizing optimal resources to complete data processing tasks is an NP-hard problem \cite{EPFL_Mageirakos_Ailamaki_2022}. The raw data query processing requires a hybrid data management tool to utilize optimal resources. The partitioning of application datasets into raw files and database tables is an NP-hard problem \cite{Zhao_Cheng_Rusu_2015c}.

\textbf{
	Maximizing Resource Utilization:} 
Maximizing resource utilization problems include NP-hard problems like resource allocation and task scheduling \cite{Singh_Bhasin_Kaveri_2021}. W. Zhao et al. \cite{Weijie_Zhao_Florin_Rusu_Bin_Dong_Kesheng_Wu_Anna_Ho_2013}, Y. Cheng et al. \cite{Cheng_Rusu_2015}, and H. Tang et al. \cite{Tang_Byna_Dong_Koziol_2020} have been monitoring resource utilization to maximize CPU, RAM, and IO utilization to reduce workload execution time. However, techniques maximizing utilization of all available resources are scarce.

\textbf{
	Cloud based Systems:} 
Reducing resource utilization to reduce costs is a key challenge for applications deployed on the cloud \cite{Viswanathan_Jindal_Karanasos_2018}. H. S. Patel et al. have proposed allocating required resources to frequent queries while limited resources to ad-hock queries to reduce costs \cite{PATEL_Qiao_Jindal_BAG_SEN_Curino_2021}. Another work proposes trading off time to complete OLTP tasks to reduce OLAP query processing tasks by 50\% \cite{Raza_Chrysogelos_Anadiotis_Ailamaki_2020}. It is known that task scheduling is also NP-hard problem and only 7.0\% papers in popular journals have focused on resource utilization \cite{Singh_Bhasin_Kaveri_2021,Rahimikhanghah2022}. Therefore, scheduling workload tasks to utilize minimal or maximum resources to reduce total WET is a promising research area for researchers.

\section{ Open Research Issues} \label{s_3_12_Open_Research_Issues}

This section discusses open research issues based on the earlier literature classification, and survey of existing tools. Table \ref{Table_4_Comparison_of_Existing_Tools_and_Techniques} compares the existing tools and techniques developed by researchers. 

The existing tools and techniques in compared based on data storage format, tool type, use of partitioning, data loading, replication, caching features and limitations faced while processing raw data. SCOPE\cite{Chaiken_Jenkins_Larson_Ramsey_Shakib_Weaver_Zhou_2008}, NoDB\cite{Alagiannis_Borovica_Branco_Idreos_Ailamaki_2012a}, Slalom\cite{Olma_Karpathiotakis_Alagiannis_Athanassoulis_Ailamaki_2020}, PDC\cite{Tang_Byna_Dong_Koziol_2020}, PCC\cite{Pimpley_Li_Sen_Srinivasan_Jindal_2022} processes raw or semi-structured data. Slalom is an improvement over NoDB with logical partitioning, but it is not open sources. Invisible loading, SCANRAW\cite{Cheng_Rusu_2015} and Partial Loading\cite{Zhao_Cheng_Rusu_2015c} techniques are hybrid systems with DBMS data loading feature to reduce reparsing. PCC allocates specific resources to each query at run time. This feature is not provided by most existing systems. However, PCC lacks partial loading and caching features. PCC, PDC and SCOPE are distributed systems with ability to process raw data stored on multiple sources or cloud storage. However, most systems do not included all the basic features required to process raw data efficiently.

\begin{table*}[htbp]
\caption{Comparison of Existing Tools and Techniques}
\label{Table_4_Comparison_of_Existing_Tools_and_Techniques}
\begin{tabular}{|P{0.02\linewidth }|P{0.14\linewidth }|P{0.08\linewidth }|P{0.08\linewidth }|P{0.07\linewidth }|P{0.1\linewidth }|P{0.05\linewidth }|P{0.05\linewidth }|P{0.13\linewidth }|}
\hline
\textbf{\#} & \textbf{Tools/ Technique} & \textbf{Data Storage} & \textbf{Tool Type} & \textbf{Partiti-oning} & \textbf{Data Loading} & \textbf{Repl-icati-on} & \textbf{Cach-ing} & \textbf{Limitation}                           \\ \hline
\textbf{1}  & \textbf{SCOPE \cite{Chaiken_Jenkins_Larson_Ramsey_Shakib_Weaver_Zhou_2008}}             & Distribu-ted Raw       & In-situ                  & Yes                   & No                    & Yes                  & No               & Reparsing                                      \\ \hline
\textbf{2}  & \textbf{NoDB \cite{Alagiannis_Borovica_Branco_Idreos_Ailamaki_2012a}}              & Raw                   & In-situ                  & None                  & No                    & No                   & Yes              & Reparsing                                      \\ \hline
\textbf{3}  & \textbf{Slalom \cite{Olma_Karpathiotakis_Alagiannis_Athanassoulis_Ailamaki_2020}}           & Raw                   & In-situ                  & Yes, Logical          & No                    & No                   & Yes              & Reparsing, Not Open source.                    \\ \hline
\textbf{4}  & \textbf{Invisible Loading \cite{Abouzied_Abadi_Silberschatz_2013}} & DB, Raw               & Hybrid, (In-situ, DBMS)  & None                  & Yes, Incremental      & Yes                  & No               & Prone to load entire dataset.                  \\ \hline
\textbf{5}  & \textbf{SCAN RAW \cite{Cheng_Rusu_2015}}  & DB, Raw               & Hybrid  & None                  & Yes, Incremental      & Yes                  & No               & Prone to load entire dataset. Not Open source. \\ \hline
\textbf{6}  & \textbf{RQP Framework \cite{Patel_Bhise_2019}}   & DB, Raw               & Hybrid  & None         & Yes, Full          & Yes                  & Yes               & High DLT \& Loads Entire dataset.                  \\ \hline
\textbf{7}  & \textbf{Partial Loading \cite{Zhao_Cheng_Rusu_2015c}, WSAC \cite{Patel_Yadav_Bhise_2021}}   & DB, Raw               & Hybrid  & Yes, VP         & Yes, Partial          & Yes                  & No               & High AET of Cost calculation                   \\ \hline
\textbf{8}  & \textbf{PDC \cite{Tang_Byna_Dong_Koziol_2020}}               & Object Data           & ODMS                     & Yes, HP       & Yes, Metadata         & Yes                  & Yes              & Underutilized Resources.                       \\ \hline
\textbf{9}  & \textbf{HTAP \cite{Raza_Chrysogelos_Anadiotis_Ailamaki_2020}} & DB                    & Row \& Col. store DBMS & No                    & Yes                   & Yes                  & Yes              & High DLT – 100\% replication.                  \\ \hline
\textbf{10}  & \textbf{PCC \cite{Pimpley_Li_Sen_Srinivasan_Jindal_2022}} & Distribu-ted Raw       & In-situ                  & Yes                   & No                    & Yes                  & No               & Reparsing. Allocates default resources to ad-hoc queries.                                    \\ \hline
\textbf{11}  & \textbf{QCA \cite{Patel_Bhise_2022}} & DB, Raw       & Hybrid                  & Yes                   & Yes                    & Yes                  & Yes               & No Real-time Resource Allocation.                                     \\ \hline
\textbf{12}  & \textbf{RAAL \cite{Li2022}} & DB, Raw       & Hybrid                  & No                   & Optional                    & Yes                  & Yes               & Cannot estimate cost for ad-hoc queries.                                     \\ \hline
\textbf{13}  & \textbf{RAW-HF \cite{Patel2024_RAW_HF_ICEIS,Patel2024_RAW_HF_SOFTWAREIMPACTS}} & DB, Raw       & Hybrid                  & Yes, VP                   & Yes, Partial                    & Yes                  & Yes               & Considers real-time resource availability. Requires more accurate query-specific resource allocation.                                     \\ \hline
\end{tabular}
\end{table*}

\textbf{Research Silos:} Current solutions lack a single raw data management system having all the features. The researchers are working in silos and keeping their work private, making improving earlier researcher work challenging. Researchers need to combine their efforts and develop a system that automatically selects the best technique to avoid reparsing based on application requirements. The automated analysis of application requirements and changing the data arrangements or storage structures using the best possible technique is still in its initial stages \cite{Idreos_Kraska_2019}. Cloudera combined multiple open-source data management systems. It provides most features, including raw data query processing and arranging data for different workload requirements. However, the Cloudera is bulky and requires more resources than traditional DBMS and In-situ engines. It also lacks the ability to select the best data management systems or a combination of systems for the given workload. There is a need for a lightweight system that can efficiently handle raw data without human intervention.

\textbf{Resource Utilization:}Techniques considering real-time resource availability  for cost effective processing of application workload are exceptional.

\textit{Optimization \& Maximization: } Incremental   loading, indexing, or caching techniques have been developed to elevate upfront utilization of resources and repetitive resource utilization while processing raw data \cite{Cheng_Rusu_2015}. The partitioning and sampling methods reduce the amount of data to be processed, reducing resource utilization \cite{Zhao_Cheng_Rusu_2015c}. However, it has been observed that most traditional and modern DBMS systems cannot utilize all available resources \cite{Ailamaki_2015}. The query performance and resource utilization cost have been considered to reduce data processing costs for frequent queries \cite{Pimpley_Li_Sen_Srinivasan_Jindal_2022}. Estimating resources required by ad-hoc queries is challenging\cite{Li2022,Patel_Bhise_2022}. Therefore, systems capable of optimizing and maximizing resource utilization that considers real-time resource availability needs to be developed to reduce workload processing costs. 
 
\textit{Cost estimation:} Application workload queries require different amount of resources based on the dataset size and data processing tools used. It is challenging to efficiently utilize available resources while distributing data among in-situ engines and DBMS to reduce total workload execution time \cite{Patel_Bhise_2022}. W. Zhao et al. \cite{Zhao_Cheng_Rusu_2015c} and L. Viswanathan et al. \cite{Viswanathan_Jindal_Karanasos_2018} have proposed to use cost functions that balance resource utilization and workload execution time to reduce data processing costs. Cost estimation is another challenging open issue where cost functions can be improved using multiple parameters like data format, distribution of the partitions, resource utilization, and operational costs.

\textbf{Multi-format Partitioning:} The partitioning data stored in multiple formats increases the complexity of partitioning algorithms which traditionally require all data in a single database format. W. Zhao et al. have proposed partitioning data between DBMS and Raw files at disk level \cite{Zhao_Cheng_Rusu_2015c}. However, the partitioning techniques that consider the distribution of hot data among high-speed storage devices like RAM and SSD in database format, while cold data on cold storage devices in raw format based on available resources are limited \cite{Borovica_Gajic_Appuswamy_Ailamaki_2016}. Repartitioning \& distribution of hot and cold data is challenging due to increased storage layers and data formats to adapt with workload changes.

\textbf{Data Aging \& Deletion:} The data generation speeds have increased tremendously in the last decade. 
The present data age is focused on keeping the data in permanent storage devices and analyzing it later to gain more knowledge. However, processing and maintaining historical data generated by applications is becoming challenging due to increased maintenance costs for large datasets \cite{Milo_2020}. Most traditional and modern tools do not provide data summarization or compression features with automatic deletion of unwanted data while preserving knowledge. 

\textbf{ML on Raw Data:} Researchers have applied ML models to clean and preprocess the raw data. However, applying ML models to every raw data query processing step is an open issue \cite{Baunsgaard_Boehm_Chaudhary_Derakhshan_GeiBelsoder_Grulich_Hildebrand_Innerebner_Markl_Neubauer_et_al_2021}. Researchers can apply ML techniques to process raw data files considering multiple features, like sampling size, error estimation, partitioning, and available memory to identify frequently accessed raw data for partial loading or caching. Applying ML to solve statistical heterogeneity, estimating query resource requirements, and scheduling allocation of resources to reduce raw data processing costs are hot research topics \cite{Pimpley_Li_Sen_Srinivasan_Jindal_2022}.

\section{Conclusion}

The paper surveyed key techniques and tools that help process raw data efficiently. The paper identifies issues faced by in-situ engines and DBMSs while processing raw data and executing queries. The paper classifies research papers that propose satisfactory resolutions for the identified issues. The analysis of each problem category helped find open issues. Researchers have leaned towards techniques that achieve optimal resource utilization while reducing workload execution time, because they reduce application running costs. The resource optimization, maximization, and cost-based techniques have been discussed to understand benefit of effective resource utilization. Most research works do not promptly evolve the available data processing tools. Because the tools and techniques build by one research group stay with that group. Other researchers trying to improve something have to redo the earlier work from the ground up. Integrating most research works into any popular DBMS is not practical or challenging due to compatibility issues like flow or structures used by researchers. The survey identifies that resource utilization can be a common point where multiple techniques can be converged. Combining multiple research works to improve the data to result time for limited resource systems can be explored for future work.

\section{Declarations}

\subsection{Ethical Approval}
Not Applicable. Paper does not contain any human and/ or animal studies.

\subsection{Availability of supporting data}
Not Applicable. No external data is used as it is a survey paper only.

\subsection{Competing interests}
Not Applicable.

\subsection{Funding}
Not Applicable. No external funding received.

\subsection{Authors' contributions}
The first author Dr. Mayank Patel has written the manuscript under the guidance of Prof. Minal Bhise. Both authors have reviewed the paper.    

\subsection{Acknowledgments}
Not Applicable. Only the Authors of the paper have contributed towards this work. 


\begin{thebibliography}{99}
\bibitem{Abadi_Boncz_Harizopoulos_2009}
Abadi, Daniel J and Boncz, Peter A and Harizopoulos, Stavros.
\newblock Column-oriented Database Systems.
\newblock VLDB Endowment. vol. 2, no. 2, pp. 1664–1665, 2009.
\newblock doi: 10.14778/1687553.1687625.
\bibitem{Abadi_Madden_Hachem_2008}
Abadi, Daniel J. and Madden, Samuel R. and Hachem, Nabil.
\newblock Column-Stores vs Row-Stores: How Different Are They Really? Categories and Subject Descriptors.
\newblock Sigmod. vol. June 9-12, pp. 967–980, 2008.
\newblock doi: 10.1145/1376616.1376712.
\bibitem{Abadi2008}
Abadi, Daniel J. and Madden, Samuel R. and Hachem, Nabil.
\newblock {Column-Stores vs . Row-Stores : How Different Are They Really ? Categories and Subject Descriptors}.
\newblock Sigmod. vol. June 9-12, pp. 967--980, 2008.
\newblock doi: 10.1145/1376616.1376712.
\bibitem{Abdurro_uf_Accetta_Aerts_Silva_Aguirre_Ahumada_Ajgaonkar_Filiz_Ak_Alam_Allende_Prieto_Almeida_et_al_2022}
Abdurro’uf and Accetta, Katherine and Aerts, Conny and Silva Aguirre, Víctor and et al.
\newblock The Seventeenth Data Release of the Sloan Digital Sky Surveys: Complete Release of MaNGA, MaStar, and APOGEE-2 Data.
\newblock The Astrophysical Journal Supplement Series. vol. 259, no. 2, pp. 35, 2022.
\newblock doi: 10.3847/1538-4365/ac4414.
\bibitem{Abouzied_Abadi_Silberschatz_2013}
Abouzied, Azza and Abadi, Daniel J. and Silberschatz, Avi.
\newblock Invisible loading.
\newblock 16th International Conference on Extending Database Technology - EDBT ’13. pp. 1–10, 2013.
\newblock http://dl.acm.org/citation.cfm?id=2452376.2452377.
\bibitem{Ailamaki_2011}
Ailamaki, Anastasia.
\newblock Managing scientific data.
\newblock International conference on Management of data, SIGMOD. pp. 1045, 2011.
\newblock http://portal.acm.org/citation.cfm?doid=1989323.1989433.
\bibitem{Ailamaki_2015}
Ailamaki, Anastasia.
\newblock Databases and hardware: The beginning and sequel of a beautiful friendship.
\newblock VLDB Endowment. vol. 8, no. 12, pp. 2058–2061, 2015.
\newblock doi: 10.14778/2824032.2824142.
\bibitem{Alagiannis_Borovica_Branco_Idreos_Ailamaki_2012a}
Alagiannis, Ioannis and Borovica, Renata and Branco, Miguel and Idreos, Stratos and Ailamaki, Anastasia.
\newblock NoDB: Efficient Query Execution on Raw Data Files.
\newblock International conference on Management of Data - SIGMOD. vol. 58, pp. 241, 2012.
\newblock doi: 10.1145/2213836.2213864.
\bibitem{Alagiannis_Borovica_Branco_Idreos_Ailamaki_2012b}
Alagiannis, Ioannis and Borovica, Renata and Branco, Miguel and Idreos, Stratos and Ailamaki, Anastasia.
\newblock NoDB in action.
\newblock VLDB Endowment. vol. 5, no. 12, pp. 1942–1945, 2012.
\newblock http://dl.acm.org/citation.cfm?id=2367502.2367543.
\bibitem{Alvarez_Ayllon_Palomo_Duarte_Dodero_2018}
Alvarez-Ayllon, Alejandro and Palomo-Duarte, Manuel and Dodero, Juan Manuel.
\newblock Interactive Data Exploration of Distributed Raw Files: A Systematic Mapping Study.
\newblock IEEE Access. vol. 7, pp. 10691–10717, 2018.
\newblock doi: 10.1109/ACCESS.2018.2882244.
\bibitem{Athena}
\newblock Amazon {Athena} - Serverless Interactive Query Service - {AWS}.
\newblock \url{https://aws.amazon.com/athena/}. 2022.
\newblock https://aws.amazon.com/athena/.
\bibitem{Amossen_2010}
Amossen, Rasmus Resen.
\newblock Vertical partitioning of relational OLTP databases using integer programming.
\newblock 2010 IEEE 26th International Conference on Data Engineering Workshops (ICDEW). pp. 93–98, 2010.
\newblock doi: 10.1109/ICDEW.2010.5452739.
\bibitem{Anagnostou_Olma_Ailamaki_2017}
Anagnostou, Antonios and Olma, Matthaios and Ailamaki, Anastasia.
\newblock Alpine: Efficient In-Situ Data Exploration in the Presence of Updates.
\newblock ACM International Conference on Management of Data - SIGMOD. pp. 1651–1654, 2017.
\newblock doi: 10.1145/3035918.3058743.
\bibitem{Andrae_2017}
Andrae, Anders S G.
\newblock Total Consumer Power Consumption Forecast.
\newblock Nordic Digital Business Summit. vol. 10, no. October, pp. 1, 2017.
\newblock https://www.researchgate.net/publication/320225452\_Total\_Consumer\_Power\_Consumption\_Forecast.
\bibitem{A_new_schedule_for_the_LHC_and_its_successor_CERN}
\newblock A new schedule for the {LHC} and its successor, {CERN}.
\newblock \url{https://home.cern/news/news/accelerators/new-schedule-lhc-and-its-successor}. 2019.
\newblock https://home.cern/news/news/accelerators/new-schedule-lhc-and-its-successor.
\bibitem{Azim_Karpathiotakis_Ailamaki_2017}
Azim, Tahir and Karpathiotakis, Manos and Ailamaki, Anastasia.
\newblock ReCache: Reactive caching for fast analytics over heterogeneous data.
\newblock VLDB Endowment. vol. 11, no. 3, pp. 324–337, 2017.
\newblock doi: 10.14778/3157794.3157801.
\bibitem{Azim_Nadeem_Ailamaki_Polytechnique_2018}
Azim, Tahir and Nadeem, Azqa and Ailamaki, Anastasia and Polytechnique, F.
\newblock Adaptive Cache Mode Selection for Queries over Raw Data.
\newblock In Ninth International Workshop on Accelerating Analytics and Data Management Systems Using Modern Processor and Storage Architectures (ADMS). no. September, 2018.
\bibitem{Bachman_1962}
Bachman Charles, W.
\newblock Integrated Data Store-The Information Processing Machine That We Need.
\newblock General Electric Computer Users Symposium. Kiamesha Lake. New York May. pp. 17--18, 1962.
\bibitem{Balazinska_Deshpande_Franklin_Gibbons_Gray_Hansen_Liebhold_Nath_Szalay_Tao_2007}
Balazinska, Magdalena and Deshpande, Amol and Franklin, Michael J. and Gibbons, Phillip B. and Gray, Jim and Hansen, Mark and Liebhold, Michael and Nath, Suman and Szalay, Alexander and Tao, Vincent.
\newblock Data Management in the Worldwide Sensor Web.
\newblock IEEE Pervasive Computing. vol. 6, no. 2, pp. 30–40, 2007.
\newblock http://ieeexplore.ieee.org/document/4160603/.
\bibitem{Baunsgaard_Boehm_Chaudhary_Derakhshan_GeiBelsoder_Grulich_Hildebrand_Innerebner_Markl_Neubauer_et_al_2021}
Baunsgaard, Sebastian and Boehm, Matthias and Chaudhary, Ankit and Derakhshan, Behrouz and Geißelsoder, Stefan and Grulich, Philipp M. and Hildebrand, Michael and Innerebner, Kevin and Markl, Volker and Neubauer, Claus and Osterburg, Sarah and Ovcharenko, Olga and Redyuk, Sergey and Rieger, Tobias and Rezaei Mahdiraji, Alireza and Wrede, Sebastian Benjamin and Zeuch, Steffen.
\newblock ExDRa: Exploratory Data Science on Federated Raw Data.
\newblock International Conference on Management of Data. pp. 2450–2463, 2021.
\newblock doi: 10.1145/3448016.3457549.
\bibitem{Carbon_nanotube_transistors_MIT}
Becky Ham.
\newblock Carbon nanotube transistors make the leap from lab to factory floor, MIT News, Massachusetts Institute of Technology.
\newblock \url{https://news.mit.edu/2020/carbon-nanotube-transistors-factory-0601}. 2020.
\newblock https://news.mit.edu/2020/carbon-nanotube-transistors-factory-0601.
\bibitem{BigQuery_Cloud_Data_Warehouse_Google_Cloud}
\newblock BigQuery: Cloud Data Warehouse - Google Cloud.
\newblock \url{https://cloud.google.com/bigquery}. 2022.
\newblock https://cloud.google.com/bigquery.
\bibitem{Bikakis_Maroulis_Papastefanatos_Vassiliadis_2018}
Bikakis, Nikos and Maroulis, Stavros and Papastefanatos, George and Vassiliadis, Panos.
\newblock RawVis: visual exploration over raw data.
\newblock European Conference on Advances in Databases and Information Systems. pp. 50--65, 2018.
\bibitem{B_Dj_Schlosser_Faust_2016}
Boissier, Martin and Dj{\"u}rken, Timo and Schlosser, Rainer and Faust, Martin.
\newblock A Cost-Aware and Workload-Based Index Advisor for Columnar In-Memory Databases.
\newblock International Conference on Information and Software Technologies, Springer. vol. 639, pp. 285–299, 2016.
\newblock doi: 10.1007/978-3-319-46254-7.
\bibitem{Boissier_Meyer_Uflacker_Tinnefeld_2015}
Boissier, Martin and Meyer, Carsten and Uflacker, Matthias and Tinnefeld, Christian.
\newblock And All of a Sudden: Main Memory Is Less Expensive Than Disk.
\newblock Workshop on Big Data Benchmarks. vol. 8991, pp. 132–144, 2015.
\newblock doi: 10.1007/978-3-319-20233-4\_12.
\bibitem{Boissier_Spivak_Meyer_2017}
Boissier, Martin and Spivak, Alexander and Meyer, Carsten.
\newblock Improving tuple reconstruction for tiered column stores: A workload-aware ansatz based on table reordering.
\newblock Australasian Computer Science Week Multiconference. pp. 1--10, 2017.
\newblock doi: 10.1145/3014812.3014838.
\bibitem{Borovica_Gajic_Idreos_Ailamaki_Zukowski_Fraser_2018}
Borovica-Gajic, Renata and Idreos, Stratos and Ailamaki, Anastasia and Zukowski, Marcin and Fraser, Campbell.
\newblock Smooth Scan: robust access path selection without cardinality estimation.
\newblock VLDB Journal. vol. 27, no. 4, pp. 521–545, 2018.
\newblock doi: 10.1007/s00778-018-0507-8.
\bibitem{Borovica_Gajic_Appuswamy_Ailamaki_2016}
Borovica-Gajić, Renata and Appuswamy, Raja and Ailamaki, Anastasia.
\newblock Cheap data analytics using cold storage devices.
\newblock VLDB Endowment. vol. 9, no. 12, pp. 1029–1040, 2016.
\newblock doi: 10.14778/2994509.2994521.
\bibitem{bib1}
Campbell, S. L. and Gear, C. W.
\newblock The index of general nonlinear {D}{A}{E}{S}.
\newblock Numer. {M}ath. vol. 72, no. 2, pp. 173--196, 1995.
\bibitem{carbone2015apache}
Carbone, Paris and Katsifodimos, Asterios and Ewen, Stephan and Markl, Volker and Haridi, Seif and Tzoumas, Kostas.
\newblock Apache flink: Stream and batch processing in a single engine.
\newblock The Bulletin of the Technical Committee on Data Engineering. vol. 38, no. 4, 2015.
\bibitem{Carbon_nanotubes_ready_to_take_torch_from_silicon}
\newblock Carbon nanotubes ready to take torch from silicon.
\newblock \url{https://www.ibm.com/blogs/research/2017/07/cnt-breakthroughs/}.
\newblock https://www.ibm.com/blogs/research/2017/07/cnt-breakthroughs/.
\bibitem{Castillo_2014}
Castillo, M.
\newblock From hard drives to flash drives to DNA drives.
\newblock American Journal of Neuroradiology. vol. 35, no. 1, pp. 1–2, 2014.
\newblock doi: 10.3174/ajnr.A3482.
\bibitem{CERN_Open_Data_Portal}
\newblock {CERN} Open Data Portal.
\newblock \url{http://opendata.cern.ch/record/15010}. 2020.
\newblock http://opendata.cern.ch/record/15010.
\bibitem{Chaiken_Jenkins_Larson_Ramsey_Shakib_Weaver_Zhou_2008}
Chaiken, Ronnie and Jenkins, Bob and Larson, Per-Ake and Ramsey, Bill and Shakib, Darren and Weaver, Simon and Zhou, Jingren.
\newblock SCOPE: Easy and Efficient Parallel Processing of Massive Data Sets.
\newblock VLDB Endowment. vol. 1, no. 2, pp. 1265–1276, 2008.
\newblock doi: 10.14778/1454159.1454166.
\bibitem{Date_Information_2016}
Cheng, Yu.
\newblock In-situ data processing over raw file.
\newblock University of California, Merced. 2016.
\bibitem{Cheng_Rusu_2015}
Cheng, Yu and Rusu, Florin.
\newblock {SCANRAW}: A Database Meta-Operator for Parallel In-Situ Processing and Loading.
\newblock ACM Transactions on Database Systems. vol. 40, no. 3, pp. 1–45, 2015.
\newblock http://doi.acm.org/10.1145/2818181.
\bibitem{Cheng_Rusu_2014}
Cheng, Yu and Rusu, Florin.
\newblock Parallel in-situ data processing with speculative loading.
\newblock International Conference on Management of Data, SIGMOD. pp. 1287–1298, 2014.
\newblock doi: 10.1145/2588555.2593673.
\bibitem{Cheng_Zhao_Rusu_2017}
Cheng, Yu and Zhao, Weijie and Rusu, Florin.
\newblock {OLA-RAW}: Scalable Exploration over Raw Data.
\newblock arXiv preprint arXiv:1702.00358. pp. 1–23, 2017.
\newblock http://arxiv.org/abs/1702.00358.
\bibitem{CityPulse_Smart_City_Datasets_Datasets}
\newblock CityPulse Smart City Datasets - Datasets.
\newblock \url{http://iot.ee.surrey.ac.uk:8080/datasets.html}. 2015.
\newblock http://iot.ee.surrey.ac.uk:8080/datasets.html.
\bibitem{AWS}
\newblock Cloud Data Warehouse – Amazon Redshift – {AWS}.
\newblock \url{https://aws.amazon.com/redshift/}. 2022.
\newblock https://aws.amazon.com/redshift/.
\bibitem{Colombo_Vandelli_2012}
Colombo, Tommaso and Vandelli, Wainer.
\newblock Novel, highly-parallel software for the online storage system of the ATLAS experiment at {CERN}: Design and performances.
\newblock 18th IEEE-NPSS Real Time Conference, RT. 2012.
\newblock doi: 10.1109/RTC.2012.6418361.
\bibitem{Data_Growth_IoT}
\newblock Data Growth, {IoT} Will Lead to Unlimited Energy Consumption If Not Controlled, Scientists Warn.
\newblock \url{https://circleid.com/posts/20160811_internet_data_growth_iot_leading_to_unlimited_energy_consumption/}. 2016.
\newblock https://circleid.com/posts/20160811\_internet\_data\_growth\_iot\_leading\_to\_unlimited\_energy\_consumption/.
\bibitem{Data_Volume_SDSS}
\newblock Data Volume - SDSS.
\newblock \url{https://www.sdss.org/dr17}. 2021.
\newblock https://www.sdss.org/dr17.
\bibitem{Ding_Tang_Liang_Elmore_Krishnan_2021}
Ding, Cong and Tang, Dixin and Liang, Xi and Elmore, Aaron J. and Krishnan, Sanjay.
\newblock CIAO: An Optimization Framework for Client-Assisted Data Loading.
\newblock 2021 IEEE 37th International Conference on Data Engineering (ICDE). pp. 1979–1984, 2021.
\newblock https://ieeexplore.ieee.org/document/9458739/.
\bibitem{DR16_SDSS}
\newblock DR16-Data Volume Table - SDSS.
\newblock \url{https://www.sdss.org/dr16}. 2019.
\newblock https://www.sdss.org/dr16.
\bibitem{Dragoman_Dragoman_2021}
Dragoman, Mircea and Dragoman, Daniela.
\newblock Nanoelectronic Devices Enriching Moore’s Law.
\newblock Atomic-Scale Electronics Beyond CMOS. no. Datta 1997, pp. 67–156, 2021.
\newblock doi: 10.1007/978-3-030-60563-6\_3.
\bibitem{D_Silva_Khan_Gaurav_Bari_2018}
D’Silva, Godson Michael and Khan, Azharuddin and Gaurav and Bari, Siddhesh.
\newblock Real-time processing of {IoT} events with historic data using Apache Kafka and Apache Spark with dashing framework.
\newblock 2nd IEEE International Conference on Recent Trends in Electronics, Information and Communication Technology (RTEICT). vol. 2018-Janua, 2017.
\newblock doi: 10.1109/RTEICT.2017.8256910.
\bibitem{Dziedzic_Karpathiotakis_Alagiannis_Appuswamy_Ailamaki_2017}
Dziedzic, Adam and Karpathiotakis, Manos and Alagiannis, Ioannis and Appuswamy, Raja and Ailamaki, Anastasia.
\newblock {DBMS} Data Loading: An Analysis on Modern Hardware.
\newblock Data Management on New Hardware. vol. 10195 LNCS, pp. 95–117, 2017.
\newblock doi: 10.1007/978-3-319-56111-0\_6.
\bibitem{Edwards_2021}
Edwards, Chris.
\newblock Moore’s Law: What Comes Next?.
\newblock Communications of the ACM. vol. 64, no. 2, pp. 12–14, 2021.
\newblock doi: 10.1145/3440992.
\bibitem{Ge_Li_Eilebrecht_Chandramouli_Kossmann_2019}
Ge, Chang and Li, Yinan and Eilebrecht, Eric and Chandramouli, Badrish and Kossmann, Donald.
\newblock Speculative Distributed CSV Data Parsing for Big Data Analytics.
\newblock International Conference on Management of Data, SIGMOD. pp. 883--899, 2019.
\newblock doi: 10.1145/3299869.3319898.
\bibitem{GitHub_HBPMedical_PostgresRAW}
\newblock GitHub - HBPMedical/PostgresRAW.
\newblock \url{https://github.com/HBPMedical/PostgresRAW}. 2018.
\newblock https://github.com/HBPMedical/PostgresRAW.
\bibitem{GitHub_RawVis_In-situ_Visual_Analytics_System}
\newblock GitHub - RawVis: In-situ Visual Analytics System.
\newblock \url{https://github.com/VisualFacts/RawVis}. 2020.
\newblock https://github.com/VisualFacts/RawVis.
\bibitem{Gorenflo_Golab_Keshav_2017}
Gorenflo, Christian and Golab, Lukasz and Keshav, Srinivasan.
\newblock Managing Sensor Data Streams.
\newblock 29th International Conference on Scientific and Statistical Database Management. pp. 1–11, 2017.
\newblock https://dl.acm.org/doi/10.1145/3085504.3085505.
\bibitem{Graefe_Idreos_Kuno_Manegold_2011}
Graefe, Goetz and Idreos, Stratos and Kuno, Harumi and Manegold, Stefan.
\newblock Benchmarking adaptive indexing.
\newblock Technology Conference on Performance Evaluation and Benchmarking. vol. 6417 LNCS, pp. 169--184, 2010.
\newblock doi: 10.1007/978-3-642-18206-8\_13.
\bibitem{Hyrise_Grund2011}
Grund, Martin and Kr, Jens and Zeier, Alexander and Cudre-mauroux, Philippe and Madden, Samuel.
\newblock {HYRISE — A Main Memory Hybrid Storage Engine}.
\newblock VLDB Endowment. vol. 4, no. 2, pp. 105--116, 2011.
\bibitem{Guo_Wang_Liang_2016}
Guo, Huadong and Wang, Lizhe and Liang, Dong.
\newblock Big Earth Data from space: a new engine for Earth science.
\newblock Science Bulletin. vol. 61, no. 7, pp. 505–513, 2016.
\newblock doi: 10.1007/s11434-016-1041-y.
\bibitem{Gvishiani_Dobrovolsky_Dzeranov_Dzeboev_2022}
Gvishiani, A. D. and Dobrovolsky, M. N. and Dzeranov, B. V. and Dzeboev, B. A.
\newblock Big Data in Geophysics and Other Earth Sciences.
\newblock Izvestiya, Physics of the Solid Earth. vol. 58, no. 1, pp. 1–29, 2022.
\newblock doi: 10.1134/S1069351322010037.
\bibitem{Hajjaji_Boulila_Farah_Romdhani_Hussain_2021}
Hajjaji, Yosra and Boulila, Wadii and Farah, Imed Riadh and Romdhani, Imed and Hussain, Amir.
\newblock Big data and {IoT}-based applications in smart environments: A systematic review.
\newblock Computer Science Review. vol. 39, pp. 100318, 2021.
\newblock doi: 10.1016/j.cosrev.2020.100318.
\bibitem{Halim2012}
Halim, Felix and Idreos, Stratos and Karras, Panagiotis and Yap, Roland H. C.
\newblock {Stochastic Database Cracking: Towards Robust Adaptive Indexing in Main-Memory Column-Stores}.
\newblock VLDB Endowment. vol. 5, no. 6, pp. 502--513, 2012.
\newblock doi: 10.14778/2168651.2168652.
\bibitem{Han_Nam_Kim_2017}
Han, Donghyoung and Nam, Yoon Min and Kim, Min Soo.
\newblock A distributed in-situ analysis method for large-scale scientific data.
\newblock International Conference on Big Data and Smart Computing, BigComp. pp. 69–75, 2017.
\newblock doi: 10.1109/BIGCOMP.2017.7881718.
\bibitem{Harbi_Abdelaziz_Kalnis_Mamoulis_2015}
Harbi, Razen and Abdelaziz, Ibrahim and Kalnis, Panos and Mamoulis, Nikos and Ebrahim, Yasser and Sahli, Majed.
\newblock Adaptive Partitioning for Very Large RDF Data.
\newblock arXiv preprint arXiv:1505.02728. 2015.
\bibitem{Helman_1989}
Helman, Paul.
\newblock A family of NP-complete data aggregation problems.
\newblock Acta Informatica. vol. 26, no. 5, pp. 485–499, 1989.
\newblock doi: 10.1007/BF00289148.
\bibitem{Henze_Gavriilidis_Zacharatou_Markl_2022}
Henze, Felix and Gavriilidis, Haralampos and Zacharatou, Eleni Tzirita and Markl, Volker.
\newblock Efficient Specialized Spreadsheet Parsing for Data Science.
\newblock 2022.
\bibitem{Idreos_Alagiannis_Johnson_Ailamaki_2011}
Idreos, Stratos and Alagiannis, Ioannis and Johnson, Ryan and Ailamaki, Anastasia.
\newblock Here are my data files. Here are my queries. Where are my results?.
\newblock 5th Biennial Conference on Innovative Data Systems Research, Conference Proceedings - CIDR. pp. 57–68, 2011.
\bibitem{Idreos_Kraska_2019}
Idreos, Stratos and Kraska, Tim.
\newblock From auto-tuning one size fits all to self-designed and learned data-intensive systems.
\newblock ACM SIGMOD International Conference on Management of Data. vol. 19, pp. 2054–2059, 2019.
\newblock doi: 10.1145/3299869.3314034.
\bibitem{Idreos_Manegold_2012}
Idreos, Stratos and Manegold, Stefan.
\newblock Adaptive Indexing in Modern Database Kernels.
\newblock 15th International Conference on Extending Database Technology, EDBT. pp. 566–569, 2012.
\bibitem{Ivanova_Kersten_Manegold_2012}
Ivanova, Milena and Kersten, Martin and Manegold, Stefan.
\newblock Data Vaults: A Symbiosis between Database Technology and Scientific File Repositories.
\newblock International Conference on Scientific and Statistical Database Management. vol. 7338 LNCS, pp. 485–494, 2012.
\newblock doi: 10.1007/978-3-642-31235-9\_32.
\bibitem{Jain_Padiya_Bhise_2017}
Jain, Anubha and Padiya, Trupti and Bhise, Minal.
\newblock Log Based Method for Faster {IoT} Queries.
\newblock In IEEE Region 10 Symposium (TENSYMP). pp. 1–4, 2017.
\bibitem{jakobsen2022near}
Jakobsen, P and Ferruit, P and de Oliveira, C Alves and Arribas, S and Bagnasco, G and Barho, R and Beck, TL and Birkmann, S and B{\"o}ker, T and Bunker, AJ and others.
\newblock The Near-Infrared Spectrograph ({NIRSpec}) on the James Webb Space Telescope-I. Overview of the instrument and its capabilities.
\newblock Astronomy \& Astrophysics. vol. 661, pp. A80, 2022.
\bibitem{Vitter1985_Random_sampling}
Jeffrey S. Vitter.
\newblock Random sampling with a reservoir.
\newblock ACM Transactions on Mathematical Software (TOMS). vol. 11, no. 1, pp. 37-57, 1985.
\newblock doi: 10.1145/3147.3165.
\bibitem{1_2_Billion_Vehicles_On_Worlds_Roads_Now_2_Billion_By_2035_Report}
John, Voelcker.
\newblock 1.2 Billion Vehicles On World’s Roads Now, 2 Billion By 2035: Report.
\newblock \url{https://www.greencarreports.com/news/1093560_1-2-billion-vehicles-on-worlds-roads-now-2-billion}. 2014.
\newblock https://www.greencarreports.com/news/1093560\_1-2-billion-vehicles-on-worlds-roads-now-2-billion-by-2035-report.
\bibitem{Jyothi_Curino_Menache_Narayanamurthy_Tumanov_Goiri_Krishnan_Kulkarni_Rao_Yaniv_et_al__2016}
Jyothi, Sangeetha Abdu and Curino, Carlo and Menache, Ishai and Narayanamurthy, Shravan Matthur and Tumanov, Alexey and Goiri, Inigo and Krishnan, Subru and Kulkarni, Janardhan and Rao, Sriram and Yaniv, Jonathan and Mavlyutov, Ruslan and Goiri, Inigo.
\newblock Morpheus: towards automated SLOs for enterprise clusters.
\newblock In 12th USENIX conference on Operating Systems Design and Implementation (OSDI). 2016.
\bibitem{Li2018_AQP_What_New}
Kaiyu Li and Guoliang Li.
\newblock Approximate Query Processing: What is New and Where to Go?.
\newblock Data Science and Engineering. vol. 3, no. 4, pp. 379-397, 2018.
\newblock doi: 10.1007/s41019-018-0074-4.
\bibitem{Karpathiotakis_Alagiannis_Ailamaki_2016}
Karpathiotakis, Manos and Alagiannis, Ioannis and Ailamaki, Anastasia.
\newblock Fast queries over heterogeneous data through engine customization.
\newblock VLDB Endowment. vol. 9, no. 12, pp. 972–983, 2016.
\newblock doi: 10.14778/2994509.2994516.
\bibitem{Karpathiotakis_Manos_Ioannis_Alagiannis_Thomas_Heinis_Miguel_Branco_2015}
Karpathiotakis, Manos and Alagiannis, Ioannis and Heinis, Thomas and Miguel, Branco and Ailamaki, Anastasia.
\newblock Just-in-time data virtualization: Lightweight data management with {ViDa}.
\newblock 7th Biennial Conference on Innovative Data Systems Research (CIDR). 2015.
\bibitem{Karpathiotakis_Branco_Alagiannis_Ailamaki_2014}
Karpathiotakis, Manos and Branco, Miguel and Alagiannis, Ioannis and Ailamaki, Anastasia.
\newblock Adaptive query processing on RAW data.
\newblock VLDB Endowment. vol. 7, no. 12, pp. 1119–1130, 2014.
\newblock doi: 10.14778/2732977.2732986.
\bibitem{Katal2022}
Katal, Avita and Dahiya, Susheela and Choudhury, Tanupriya.
\newblock {Energy efficiency in cloud computing data center: a survey on hardware technologies}.
\newblock Cluster Computing. vol. 25, no. 1, pp. 675--705, 2022.
\newblock doi: 10.1007/S10586-021-03431-Z/FIGURES/16.
\bibitem{katal2023energy}
Katal, Avita and Dahiya, Susheela and Choudhury, Tanupriya.
\newblock Energy efficiency in cloud computing data centers: a survey on software technologies.
\newblock Cluster Computing. vol. 26, no. 3, pp. 1845--1875, 2023.
\bibitem{Kester_Athanassoulis_Idreos_2017}
Kester, Michael S. and Athanassoulis, Manos and Idreos, Stratos.
\newblock Access path selection in main-memory optimized data systems: Should I scan or should I probe?.
\newblock ACM SIGMOD International Conference on Management of Data. vol. Part F1277, pp. 715–730, 2017.
\newblock doi: 10.1145/3035918.3064049.
\bibitem{Kim_Lee_Kim_Moon_2018}
Kim, Sangchul and Lee, Junhee and Kim, Taehoon and Moon, Bongki.
\newblock Scalable parallel data loading in SciDB.
\newblock International Conference on Big Data, Big Data. pp. 3443–3446, 2017.
\newblock doi: 10.1109/BigData.2017.8258331.
\bibitem{Kipf_Pandey_Bottcher_Braun_Neumann_Kemper_2019}
Kipf, Andreas and Pandey, Varun and Bottcher, Jan and Braun, Lucas and Neumann, Thomas and Kemper, Alfons.
\newblock Scalable analytics on fast data.
\newblock ACM Transactions on Database Systems. vol. 44, no. 1, 2019.
\newblock doi: 10.1145/3283811.
\bibitem{State_IoT}
Knud, Lasse Lueth.
\newblock State of the {IoT} 2018: Number of {IoT} devices now at 7B – Market accelerating.
\newblock \url{https://iot-analytics.com/state-of-the-iot-update-q1-q2-2018-number-of-iot-devices-now-7b/}. 2018.
\newblock https://iot-analytics.com/state-of-the-iot-update-q1-q2-2018-number-of-iot-devices-now-7b/.
\bibitem{Lesser_2017}
Lesser, Alex.
\newblock The Cloud Vs. In-House Infrastructure: Deciding Which Is Best For Your Organization.
\newblock Forbes Technology Council. pp. 2, 2017.
\newblock https://www.forbes.com/sites/forbestechcouncil/2017/07/25/the-cloud-vs-in-house-infrastructure-deciding-which-is-best-for-your-organization/\#462a5b6320f6.
\bibitem{Stoica_Radu_Justin_J_Levandoski_2013}
Levandoski, J. J. and Larson, P-A and Stoica, R.
\newblock Identifying hot and cold data in main-memory databases.
\newblock 29th International Conference on Data Engineering (ICDE). pp. 26--37, 2013.
\newblock doi: 10.1109/ICDE.2013.6544811.
\bibitem{Li_Zhou_Cao_2021}
Li, Guoliang and Zhou, Xuanhe and Cao, Lei.
\newblock AI Meets Database: AI4DB and DB4AI.
\newblock International Conference on Management of Data. pp. 2859–2866, 2021.
\newblock doi: 10.1145/3448016.3457542.
\bibitem{Li_Hongjian2022}
Li, Hongjian and Fang, Hai and Dai, Hongxi and Zhou, Tao and Shi, Wenhu and Wang, Jingjing and Xu, Chen.
\newblock {A cost-efficient scheduling algorithm for streaming processing applications on cloud}.
\newblock Cluster Computing. vol. 25, no. 2, pp. 781--803, 2022.
\newblock doi: 10.1007/S10586-021-03462-6/FIGURES/19.
\bibitem{Li2022}
Li, Yan and Wang, Liwei and Wang, Sheng and Sun, Yuan and Peng, Zhiyong.
\newblock {A Resource-Aware Deep Cost Model for Big Data Query Processing}.
\newblock Proceedings - International Conference on Data Engineering. vol. 2022-May, pp. 885--897, 2022.
\newblock doi: 10.1109/ICDE53745.2022.00071.
\bibitem{Li_Katsipoulakis_Chandramouli_Goldstein_Kossmann_2017}
Li, Yinan and Katsipoulakis, Nikos R. and Chandramouli, Badrish and Goldstein, Jonathan and Kossmann, Donald.
\newblock Mison: A Fast JSON Parser for Data Analytics.
\newblock VLDB Endowment. vol. 10, no. 10, pp. 1118–1129, 2017.
\newblock doi: 10.14778/3115404.3115416.
\bibitem{Li_Wen_Yuan_2018}
Li, Yun and Wen, Yanlong and Yuan, Xiaojie.
\newblock Online Aggregation: A Review.
\newblock International Conference on Web Information Systems and Applications. vol. 11242 LNCS, pp. 103--114, 2018.
\newblock doi: 10.1007/978-3-030-02934-0\_10.
\bibitem{Mamoulis_2008}
Ludaescher, Bertram and Mamoulis, Nikos.
\newblock Scientific and Statistical Database Management.
\newblock Springer. 2010.
\bibitem{Lu_Cheng_Gong_Guan_2011}
Lu, Xuefeng and Cheng, Chengqi and Gong, Jianya and Guan, Li.
\newblock Review of data storage and management technologies for massive remote sensing data.
\newblock Sci China Technol Sci. vol. 54, no. 12, pp. 3220–3232, 2011.
\newblock doi: 10.1007/s11431-011-4549-z.
\bibitem{EPFL_Mageirakos_Ailamaki_2022}
Mancini, Riccardo and Karthik, Srinivas and Chandra, Bikash and Mageirakos, Vasilis and Ailamaki, Anastasia.
\newblock Efficient massively parallel join optimization for large queries.
\newblock International Conference on Management of Data, SIGMOD. pp. 122--135, 2022.
\bibitem{Ma_Shanghooshabad_Almasi_Kurmanji_Triantafillou_2021}
Ma, Qingzhi and Shanghooshabad, Ali M and Almasi, Mehrdad and Kurmanji, Meghdad and Triantafillou, Peter.
\newblock Learned Approximate Query Processing: Make it Light, Accurate and Fast.
\newblock 11th Annual Conference on Innovative Data Systems Research (CIDR). pp. 11, 2021.
\bibitem{Maroulis_Bikakis_Papastefanatos_Vassiliadis_Vassiliou_2021}
Maroulis, Stavros and Bikakis, Nikos and Papastefanatos, George and Vassiliadis, Panos and Vassiliou, Yannis.
\newblock Adaptive Indexing for In-situ Visual Exploration and Analytics.
\newblock 23rd International Workshop on Design, Optimization, Languages and Analytical Processing of Big Data (DOLAP). 2021.
\bibitem{Maroulis_Bikakis_Papastefanatos_Vassiliadis_Vassiliou_Maroulis_Bikakis_Papastefanatos_Vasssiliadis_2022}
Maroulis, Stavros and Bikakis, Nikos and Papastefanatos, George and Vassiliadis, Panos and Vassiliou, Yannis.
\newblock Resource-aware adaptive indexing for in situ visual exploration and analytics.
\newblock The VLDB Journal. pp. 1--29, 2022.
\bibitem{Patel2024_RAW_HF_ICEIS}
Mayank Patel and Minal Bhise.
\newblock A Hybrid Framework for Resource-Efficient Query Processing by Effective Utilization of Existing Resources.
\newblock 26th International Conference on Enterprise Information Systems (ICEIS). 2024.
\bibitem{Patel2024_RAW_HF_SOFTWAREIMPACTS}
Mayank Patel and Minal Bhise.
\newblock RAW-HF framework to monitor and allocate resources in real time for database management systems.
\newblock Software Impacts. vol. 20, pp. 100643, 2024.
\newblock doi: 10.1016/j.simpa.2024.100643.
\bibitem{Datar2002_SLIDING_WINDOWS}
Mayur Datar and Aristides Gionis and Piotr Indyk and Rajeev Motwani and Siam J Comput.
\newblock MAINTAINING STREAM STATISTICS OVER SLIDING WINDOWS.
\newblock Society for Industrial and Applied Mathematics. vol. 31, no. 6, pp. 1794-1813, 2002.
\newblock doi: 10.5555/545381.545466.
\bibitem{Mershad_Hamieh_2021}
Mershad, Khaleel and Hamieh, Ali.
\newblock {SDMS}: smart database management system for accessing heterogeneous databases.
\newblock International Journal of Intelligent Information and Database Systems. vol. 14, no. 2, 2021.
\newblock doi: 10.1504/IJIIDS.2021.114513.
\bibitem{Milo_2020}
Milo, Tova.
\newblock Getting Rid of Data.
\newblock Journal of Data and Information Quality. vol. 12, no. 1, pp. 1–7, 2020.
\newblock doi: 10.1145/3326920.
\bibitem{Moll_Zalewski_Pillai_Madden_Stonebraker_Gadepally_2017}
Moll, Oscar and Zalewski, Aaron and Pillai, Sudeep and Madden, Sam and Stonebraker, Michael and Gadepally, Vijay.
\newblock Exploring big volume sensor data with vroom.
\newblock VLDB Endowment. vol. 10, no. 12, pp. 1973–1976, 2017.
\newblock doi: 10.14778/3137765.3137822.
\bibitem{Moore_1975}
Moore, Gordon E.
\newblock Cramming more components onto integrated circuits.
\newblock McGraw-Hill, New York. 1965.
\bibitem{Muhlbauer_Rodiger_Seilbeck_Reiser_Kemper_Neumann_2014}
Muhlbauer, Tobias and Rodiger, Wolf and Seilbeck, Robert and Reiser, Angelika and Kemper, Alfons and Neumann, Thomas.
\newblock Instant loading for main memory databases.
\newblock VLDB Endowment. vol. 6, no. 14, pp. 1702–1713, 2014.
\newblock doi: 10.14778/2556549.2556555.
\bibitem{Na_Lee_Lee_Cho_Lee_Yang_Song_Kavala_Kim_Jang_et_al__2021}
Na, Daehoon and Lee, Jang-woo and Lee, Seon-Kyoo and Cho, Hwasuk and Lee, Junha and Yang, Manjae and Song, Eunjin and Kavala, Anil and Kim, Tongsung and Jang, Dong-Su and others.
\newblock A 1.8-Gb/s/Pin 16-Tb NAND Flash Memory Multi-Chip Package With F-Chip for High-Performance and High-Capacity Storage.
\newblock IEEE Journal of Solid-State Circuits. vol. 56, no. 4, pp. 1129--1140, 2021.
\bibitem{Earthdata_Cloud_Evolution_Earthdata}
{NASA}.
\newblock Earthdata Cloud Evolution - Earthdata.
\newblock \url{https://earthdata.nasa.gov/eosdis/cloud-evolution}. 2022.
\newblock https://earthdata.nasa.gov/eosdis/cloud-evolution.
\bibitem{NASA_Earth_Science_Data_NASA_Earth_Observing_System2022}
{NASA}.
\newblock NASA Earth Science Data - NASA’s Earth Observing System.
\newblock \url{https://eospso.gsfc.nasa.gov/content/nasa-earth-science-data}. 2022.
\newblock https://eospso.gsfc.nasa.gov/content/nasa-earth-science-data.
\bibitem{Olma_Karpathiotakis_Alagiannis_Athanassoulis_Ailamaki_2017}
Olma, Matthaios and Karpathiotakis, Manos and Alagiannis, Ioannis and Athanassoulis, Manos and Ailamaki, Anastasia.
\newblock Slalom: Coasting Through Raw Data via Adaptive Partitioning and Indexing.
\newblock VLDB Endowment. vol. 10, no. 10, pp. 1106–1117, 2017.
\newblock doi: 10.14778/3115404.3115415.
\bibitem{Olma_Karpathiotakis_Alagiannis_Athanassoulis_Ailamaki_2020}
Olma, Matthaios and Karpathiotakis, Manos and Alagiannis, Ioannis and Athanassoulis, Manos and Ailamaki, Anastasia.
\newblock Adaptive partitioning and indexing for in situ query processing.
\newblock The VLDB Journal. vol. 29, no. 1, pp. 569–591, 2020.
\newblock https://doi.org/10.1007/s00778-019-00580-x.
\bibitem{ordonez2024energy}
Ordonez, Carlos and Macyna, Wojciech and Bellatreche, Ladjel.
\newblock Energy-Aware Analytics in the Cloud.
\newblock Proceedings of the International Workshop on Big Data in Emergent Distributed Environments. pp. 1--6, 2024.
\bibitem{Ozsu_Valduriez_2011}
Ozsu, M. Tamer and Valduriez, Patrick.
\newblock Principles of Distributed Database Systems, Third Edition.
\newblock Springer New York. 2011.
\newblock doi: 10.1007/978-1-4419-8834-8.
\bibitem{Padiya_Bhise_2017}
Padiya, Trupti and Bhise, Minal.
\newblock DWAHP: Workload Aware Hybrid Partitioning and Distribution of RDF Data.
\newblock In 21st International Database Engineering \& Applications Symposium (IDEAS). pp. 235–241, 2017.
\bibitem{Palkar_Abuzaid_Bailis_Zaharia_2018}
Palkar, Shoumik and Abuzaid, Firas and Bailis, Peter and Zaharia, Matei.
\newblock Filter before you parse.
\newblock VLDB Endowment. vol. 11, no. 11, pp. 1576–1589, 2018.
\newblock https://dl.acm.org/doi/10.14778/3236187.3236207.
\bibitem{Pandat_Gupta_Bhise_2021}
Pandat, Ami and Gupta, Nidhi and Bhise, Minal.
\newblock Load Balanced Semantic Aware Distributed RDF Graph.
\newblock 25th International Database Engineering \& Applications Symposium (IDEAS). pp. 127–133, 2021.
\newblock https://dl.acm.org/doi/10.1145/3472163.3472167.
\bibitem{PATEL_Qiao_Jindal_BAG_SEN_Curino_2021}
Patel, Hiren Shantilal and Shi, QIAO and Jindal, Alekh and Bag, Malay Kumar and Sen, Rathijit and Curino, Carlo Aldo.
\newblock Resource optimization for serverless query processing.
\newblock Google Patents. 2021.
\bibitem{Patel_2016}
Patel, Jignesh M.
\newblock Operational NoSQL systems: what's new and what's next?.
\newblock Computer. vol. 49, no. 4, pp. 23--30, 2016.
\bibitem{Patel_Bhise_2019}
Patel, Mayank and Bhise, Minal.
\newblock Raw Data Processing Framework for {IoT}.
\newblock 10th international conference on communication systems and networks, COMSNETS. pp. 1–5, 2019.
\bibitem{Patel_Bhise_2022}
Patel, Mayank and Bhise, Minal.
\newblock Query Complexity Based Optimal Processing of Raw Data.
\newblock 10th Region 10 Humanitarian Technology Conference (R10-HTC). 2022.
\newblock doi: 10.48550/arxiv.2205.05938.
\bibitem{Patel_Bhise_2023_MUAR}
Patel, Mayank and Bhise, Minal.
\newblock {MUAR: Maximizing Utilization of Available Resources for Query Processing}.
\newblock 2023 IEEE/ACM 23rd International Symposium on Cluster, Cloud and Internet Computing Workshops (CCGridW). pp. 176-183, 2023.
\newblock doi: 10.1109/CCGridW59191.2023.00040.
\bibitem{Patel_Yadav_Bhise_2021}
Patel, Mayank and Yadav, Nitish and Bhise, Minal.
\newblock Workload aware Cost-based Partial loading of Raw data for Limited Storage Resources.
\newblock Futuristic Trends in Network and Communication Technologies FTNCT. pp. 1–12, 2021.
\bibitem{Pathade_Agrawal_Parekh_Kumar_2021}
Pathade, Takshashila and Agrawal, Yash and Parekh, Rutu and Kumar, Mekala Girish.
\newblock Structure fortification of mixed CNT bundle interconnects for nano integrated circuits using constraint-based particle swarm optimization.
\newblock IEEE Transactions on Nanotechnology. vol. 20, pp. 194–204, 2021.
\newblock doi: 10.1109/TNANO.2021.3058760.
\bibitem{Petraki_Idreos_Manegold_2015}
Petraki, Eleni and Idreos, Stratos and Manegold, Stefan.
\newblock Holistic Indexing in Main-memory Column-stores.
\newblock International Conference on Management of Data, SIGMOD. pp. 1153--1166, 2015.
\bibitem{Petraki_Manegold_2015}
Petraki, Eleni and Manegold, Stefan.
\newblock Holistic Indexing in Main-memory Column.
\newblock SIGMOD’15. 2015.
\bibitem{Pimpley_Li_Sen_Srinivasan_Jindal_2022}
Pimpley, Anish and Li, Shuo and Sen, Rathijit and Srinivasan, Soundararajan and Jindal, Alekh.
\newblock Towards Optimal Resource Allocation for Big Data Analytics.
\newblock International Conference on Extending Database Technology. 2022.
\newblock doi: 10.48786/edbt.2022.20.
\bibitem{PostgreSQL}
\newblock PostgreSQL: The world’s most advanced open source database.
\newblock \url{https://www.postgresql.org/}. 2022.
\newblock https://www.postgresql.org/.
\bibitem{Puiu_Barnaghi_Member_Tonjes_Kumper_Ali_Mileo_Parreira_Fischer_Kolozali_et_al_2016}
Puiu, D A N and Barnaghi, Payam and Member, Senior and Tonjes, Ralf and Kumper, Daniel and Ali, Muhammad Intizar and Mileo, Alessandra and Parreira, Josiane Xavier and Fischer, Marten and Kolozali, Sefki and Farajidavar, Nazli and Gao, Feng and Iggena, Thorben and Pham, Thu-le and Nechifor, Cosmin-septimiu and Puschmann, Daniel and Fernandes, Joao.
\newblock CityPulse: Large Scale Data Analytics Framework for Smart Cities.
\newblock IEEE Access. vol. 4, 2016.
\bibitem{Qin_Sheng_Falkner_Dustdar_Wang_Vasilakos_2016}
Qin, Yongrui and Sheng, Quan Z. and Falkner, Nickolas J.G. G and Dustdar, Schahram and Wang, Hua and Vasilakos, Athanasios V.
\newblock When things matter: A survey on data-centric internet of things.
\newblock Journal of Network and Computer Applications. vol. 64, pp. 137–153, 2016.
\newblock doi: 10.1016/j.jnca.2015.12.016.
\bibitem{Rahimikhanghah2022}
Rahimikhanghah, Aryan and Tajkey, Melika and Rezazadeh, Bahareh and Rahmani, Amir Masoud.
\newblock {Resource scheduling methods in cloud and fog computing environments: a systematic literature review}.
\newblock Cluster Computing. vol. 25, no. 2, pp. 911--945, 2022.
\newblock doi: 10.1007/S10586-021-03467-1/FIGURES/6.
\bibitem{Raza_Chrysogelos_Anadiotis_Ailamaki_2020}
Raza, Aunn and Chrysogelos, Periklis and Anadiotis, Angelos Christos and Ailamaki, Anastasia.
\newblock Adaptive {HTAP} through Elastic Resource Scheduling.
\newblock International Conference on Management of Data, SIGMOD. pp. 2043–2054, 2020.
\newblock doi: 10.1145/3318464.3389783.
\bibitem{Reus_2013}
Reus, Vítor Uwe.
\newblock Query processing on raw files.
\newblock Seminar “Recent Trends in Database Research. pp. 13, 2013.
\bibitem{Riggs_Tufail_Parvez_Sarwat_2020}
Riggs, H. and Tufail, S. and Parvez, I. and Sarwat, A.
\newblock Survey of Solid State Drives, Characteristics, Technology, and Applications.
\newblock IEEE SOUTHEASTCON. vol. 2020-March, 2020.
\newblock doi: 10.1109/SoutheastCon44009.2020.9249760.
\bibitem{DDR5_Memory_Specification}
Ryan, Smith.
\newblock {DDR5} Memory Specification Released: Setting the Stage for {DDR5}-6400 And Beyond.
\newblock \url{https://www.anandtech.com/show/15912/ddr5-specification}. 2020.
\newblock https://www.anandtech.com/show/15912/ddr5-specification-released-setting-the-stage-for-ddr56400-and-beyond.
\bibitem{Saxena_Singh_2021}
Saxena, Deepika and Singh, Ashutosh Kumar.
\newblock A proactive autoscaling and energy-efficient VM allocation framework using online multi-resource neural network for cloud data center.
\newblock Neurocomputing. vol. 426, pp. 248–264, 2021.
\newblock doi: 10.1016/j.neucom.2020.08.076.
\bibitem{Shaikhha_Schleich_Ghita_Olteanu_2020}
Shaikhha, Amir and Schleich, Maximilian and Ghita, Alexandru and Olteanu, Dan.
\newblock Multi-layer optimizations for end-to-end data analytics.
\newblock 18th ACM/IEEE International Symposium on Code Generation and Optimization, CGO. vol. 13, pp. 145–157, 2020.
\newblock doi: 10.1145/3368826.3377923.
\bibitem{Shanbhag_Lu_Madden_2016}
Shanbhag, Anil and Lu, Yi and Madden, Samuel.
\newblock Amoeba: A Shape changing Storage System for Big Data.
\newblock VLDB Endowment. vol. 9, no. 13, pp. 1569–1572, 2016.
\bibitem{Shang_Liang_Tang_Ding_Elmore_Krishnan_Franklin_2020}
Shang, Zechao and Liang, Xi and Tang, Dixin and Ding, Cong and Elmore, Aaron J and Krishnan, Sanjay and Franklin, Michael J.
\newblock CrocodileDB: Efficient Database Execution through Intelligent Deferment.
\newblock 10th Annual Conference on Innovative Data Systems Research (CIDR). 2020.
\bibitem{Siddiqui_Jindal_Qiao_Patel_Le_2020}
Siddiqui, Tarique and Jindal, Alekh and Qiao, Shi and Patel, Hiren and Le, Wangchao.
\newblock Cost Models for Big Data Query Processing: Learning, Retrofitting, and Our Findings.
\newblock ACM SIGMOD International Conference on Management of Data. vol. 15, pp. 99–113, 2020.
\newblock doi: 10.1145/3318464.3380584.
\bibitem{Silva_Faria_Barros_Hruschka_Carvalho_Gama_2013}
Silva, Jonathan A and Faria, Elaine R and Barros, Rodrigo C and Hruschka, Eduardo R and Carvalho, André C P L F de and Gama, João.
\newblock Data stream clustering: A Survey.
\newblock ACM Computing Surveys. vol. 46, no. 1, pp. 1–31, 2013.
\newblock doi: 10.1145/2522968.2522981.
\bibitem{Silva_Leite_Camata_de_Oliveira_Coutinho_Valduriez_Mattoso_2017}
Silva, Vítor and Leite, José and Camata, José J. and de Oliveira, Daniel and Coutinho, Alvaro L.G.A. and Valduriez, Patrick and Mattoso, Marta.
\newblock Raw data queries during data-intensive parallel workflow execution.
\newblock Future Generation Computer Systems. vol. 75, pp. 402–422, 2017.
\newblock doi: 10.1016/J.FUTURE.2017.01.016.
\bibitem{Singh_Bhasin_Kaveri_2021}
Singh, Harvinder and Bhasin, Anshu and Kaveri, Parag Ravikant.
\newblock QRAS: efficient resource allocation for task scheduling in cloud computing.
\newblock SN Applied Sciences. vol. 3, no. 4, pp. 1–7, 2021.
\newblock doi: 10.1007/S42452-021-04489-5/FIGURES/4.
\bibitem{Sirin_Dwarkadas_Ailamaki_2021}
Sirin, Utku and Dwarkadas, Sandhya and Ailamaki, Anastasia.
\newblock Workload Interference Analysis for {HTAP}*.
\newblock 11th Annual Conference on Innovative Data Systems Research (CIDR). 2021.
\bibitem{CasJobs}
\newblock Skyserver - CasJobs.
\newblock \url{http://skyserver.sdss.org/CasJobs/}. 2021.
\newblock http://skyserver.sdss.org/CasJobs/.
\bibitem{Stonebraker_Abadi_Batkin_Chen_Cherniack_Ferreira_Lau_Lin_Madden_ONeil_et_al_2018}
Stonebraker, Mike and Abadi, Daniel J. and Batkin, Adam and Chen, Xuedong and Cherniack, Mitch and Ferreira, Miguel and Lau, Edmond and Lin, Amerson and Madden, Sam and O’Neil, Elizabeth and O’Neil, Pat and Rasin, Alex and Tran, Nga and Zdonik, Stan.
\newblock C-store: a column-oriented DBMS.
\newblock Making Databases Work: the Pragmatic Wisdom of Michael Stonebraker. vol. 10, pp. 491–518, 2018.
\newblock doi: 10.1145/3226595.3226638.
\bibitem{Storage_CERN}
\newblock Storage, {CERN}.
\newblock \url{https://home.cern/science/computing/storage}. 2022.
\newblock https://home.cern/science/computing/storage.
\bibitem{Chaudhuri2017_AQP_No_Silver_Bullet}
Surajit Chaudhuri and Bolin Ding and Srikanth Kandula.
\newblock Approximate Query Processing: No Silver Bullet.
\newblock Proceedings of the 2017 ACM International Conference on Management of Data. vol. Part F127746, pp. 511-519, 2017.
\newblock doi: 10.1145/3035918.3056097.
\bibitem{GNOME}
\newblock System Monitor - GNOME Library.
\newblock \url{https://help.gnome.org/users/gnome-system-monitor/}. 2021.
\newblock https://help.gnome.org/users/gnome-system-monitor/.
\bibitem{Tang_Byna_Dong_Koziol_2020}
Tang, Houjun and Byna, Suren and Dong, Bin and Koziol, Quincey.
\newblock Parallel query service for object-centric data management systems.
\newblock 34th International Parallel and Distributed Processing Symposium Workshops, IPDPSW. pp. 406–415, 2020.
\newblock doi: 10.1109/IPDPSW50202.2020.00076.
\bibitem{Task_Manager}
\newblock Task Manager (Windows).
\newblock \url{https://en.wikipedia.org/wiki/Task_Manager_(Windows)}. 2022.
\newblock \url{https://en.wikipedia.org/wiki/Task_Manager_(Windows)}.
\bibitem{The_Linked_Open_Data_Cloud}
\newblock The Linked Open Data Cloud.
\newblock \url{https://lod-cloud.net/}. 2020.
\newblock https://lod-cloud.net/.
\bibitem{TPC_Homepage}
\newblock TPC-Homepage.
\newblock \url{http://tpc.org/}. 2022.
\newblock http://tpc.org/.
\bibitem{htop}
\newblock Ubuntu Manpage: htop - interactive process viewer.
\newblock \url{http://manpages.ubuntu.com/manpages/bionic/man1/htop.1.html}. 2021.
\newblock http://manpages.ubuntu.com/manpages/bionic/man1/htop.1.html.
\bibitem{iotop}
\newblock Ubuntu Manpage: iotop - simple top-like I/O monitor.
\newblock \url{http://manpages.ubuntu.com/manpages/focal/en/man8/iotop.8.html}. 2021.
\newblock http://manpages.ubuntu.com/manpages/focal/en/man8/iotop.8.html.
\bibitem{sar}
\newblock Ubuntu Manpage: sar - Collect, report, or save system activity information.
\newblock \url{https://manpages.ubuntu.com/manpages/xenial/man1/sar.sysstat.1.html}. 2021.
\newblock https://manpages.ubuntu.com/manpages/xenial/man1/sar.sysstat.1.html.
\bibitem{top}
\newblock Ubuntu Manpage: top - display Linux processes.
\newblock \url{https://manpages.ubuntu.com/manpages/xenial/man1/top.1.html}. 2021.
\newblock https://manpages.ubuntu.com/manpages/xenial/man1/top.1.html.
\bibitem{vmstat}
\newblock Ubuntu Manpage: vmstat - Report virtual memory statistics.
\newblock \url{http://manpages.ubuntu.com/manpages/bionic/man8/vmstat.8.html}. 2021.
\newblock http://manpages.ubuntu.com/manpages/bionic/man8/vmstat.8.html.
\bibitem{Evaluation_of_Stream_Processing_Frameworks9025240}
van Dongen, Giselle and Van den Poel, Dirk.
\newblock Evaluation of Stream Processing Frameworks.
\newblock IEEE Transactions on Parallel and Distributed Systems. vol. 31, no. 8, pp. 1845-1858, 2020.
\newblock doi: 10.1109/TPDS.2020.2978480.
\bibitem{Vasani_Pandey_Bhise_Padiya_2013}
Vasani, Sandeep and Pandey, Mohit and Bhise, Minal and Padiya, Trupti.
\newblock Faster Query Execution for Partitioned RDF Data.
\newblock International Conference on Distributed Computing and Internet Technology, ICDCIT. vol. 7753, pp. 547–560, 2013.
\newblock doi: 10.1007/978-3-642-36071-8-44.
\bibitem{Viswanathan_Jindal_Karanasos_2018}
Viswanathan, Lalitha and Jindal, Alekh and Karanasos, Konstantinos.
\newblock Query and Resource Optimization: Bridging the Gap.
\newblock 34th International Conference on Data Engineering (ICDE). pp. 1384–1387, 2018.
\newblock doi: 10.1109/ICDE.2018.00156.
\bibitem{Wang_Zhang_Huang_Ghori_Sadiq_Ghani_2018}
Wang, Yu and Zhang, Qi and Huang, Xiao and Ghori, Muhammad Rizwan and Sadiq, Ali Safa and Ghani, Abdul.
\newblock Smart Traffic Management System for Traffic Control using Automated Mechanical and Electronic Devices.
\newblock IOP Conference Series: Materials Science and Engineering. vol. 377, no. 1, pp. 012201, 2018.
\newblock doi: 10.1088/1757-899X/377/1/012201.
\bibitem{Warnock_Keaty_Petrovick_Clabes_Kircher_Krauter_Restle_Zoric_Anderson_2002}
Warnock, J. D. and Keaty, J. M. and Petrovick, J. and Clabes, J. G. and Kircher, C. J. and Krauter, B. L. and Restle, P. J. and Zoric, B. A. and Anderson, C. J.
\newblock The circuit and physical design of the POWER4 microprocessor.
\newblock IBM Journal of Research and Development. vol. 46, no. 1, pp. 27–51, 2002.
\newblock doi: 10.1147/rd.461.0027.
\bibitem{Watson_Das_Ray_2021}
Watson, Alex and Das, Suvam Kumar and Ray, Suprio.
\newblock DaskDB: Scalable Data Science with Unified Data Analytics and In Situ Query Processing.
\newblock 8th International Conference on Data Science and Advanced Analytics (DSAA). pp. 1–10, 2021.
\newblock doi: 10.1109/DSAA53316.2021.9564218.
\bibitem{Watson2021}
Watson, Alex and Das, Suvam Kumar and Ray, Suprio.
\newblock {DaskDB: Scalable Data Science with Unified Data Analytics and In Situ Query Processing}.
\newblock 8th International Conference on Data Science and Advanced Analytics (DSAA). pp. 1--10, 2021.
\newblock doi: 10.1109/DSAA53316.2021.9564218.
\bibitem{Weikum_2011}
Weikum, Gerhard.
\newblock Database researchers: plumbers or thinkers?.
\newblock Proc. 14th Int. Conf. on Extending Database Technology. vol. 31, no. 3, pp. 9–10, 2011.
\newblock doi: 10.1145/1951365.1951368.
\bibitem{Witkowski_Colgan_Brumm_Cruanes_Baer_2011}
Witkowski, A. and Colgan, M. and Brumm, A. and Cruanes, T. and Baer, H.
\newblock Performant and scalable data loading with Oracle Database 11g.
\newblock Oracle. no. March, 2011.
\bibitem{Wu_Jindal_Amizadeh_Patel_Le_Qiao_Rao_2018}
Wu, Chenggang and Jindal, Alekh and Amizadeh, Saeed and Patel, Hiren and Le, Wangchao and Qiao, Shi and Rao, Sriram.
\newblock Towards a Learning Optimizer for Shared Clouds.
\newblock Towards a Learning Optimizer for Shared Clouds. PVLDB. vol. 12, no. 3, pp. 210–222, 2018.
\newblock doi: 10.14778/3291264.3291267.
\bibitem{Wu_Polychroniou_Barker_Kim_Ross_2014}
Wu, Lisa and Polychroniou, Orestis and Barker, Raymond J. and Kim, Martha A. and Ross, Kenneth A.
\newblock Energy analysis of hardware and software range partitioning.
\newblock ACM Transactions on Computer Systems. vol. 32, no. 3, 2014.
\newblock doi: 10.1145/2638550.
\bibitem{B_Sheng_Taylor_Qin_2015}
Zhang, Wei Emma and Sheng, Quan Z and Taylor, Kerry and Qin, Yongrui.
\newblock {Identifying and Caching Hot Triples for Efficient RDF Query Processing}.
\newblock International Conference on Database Systems for Advanced Applications. vol. 1, pp. 259--274, 2015.
\newblock doi: 10.1007/978-3-319-18123-3\_16.
\bibitem{Zhao_Cheng_Rusu_2015a}
Zhao, Weijie and Cheng, Yu and Rusu, Florin.
\newblock Workload-Driven Vertical Partitioning for Effective Query Processing over Raw Data.
\newblock pp. 1–21, 2015.
\newblock http://arxiv.org/abs/1503.08946.
\bibitem{Zhao_Cheng_Rusu_2015c}
Zhao, Weijie and Cheng, Yu and Rusu, Florin.
\newblock Vertical partitioning for query processing over raw data.
\newblock 27th International Conference on Scientific and Statistical Database Management. pp. 1–12, 2015.
\newblock doi: 10.1145/2791347.2791369.
\bibitem{Weijie_Zhao_Florin_Rusu_Bin_Dong_Kesheng_Wu_Anna_Ho_2013}
Zhao, Weijie and Rusu, Florin and Dong, Bin and Wu, Kesheng and Ho, Anna Y. Q. and Nugent, Peter.
\newblock {Distributed Caching for Complex Querying of Raw Arrays}.
\newblock Radiology. vol. 266, no. 1, pp. 326--336, 2018.
\newblock doi: 10.1148/radiol.12112428.
\end{thebibliography}
\end{document}